\makeatletter
\def\input@path{{Paper/}}
\makeatother
\documentclass[submission,Phys]{SciPost}
\usepackage{booktabs}
\usepackage{microtype}
\usepackage[T1]{fontenc}
\usepackage{lmodern}
\usepackage{amsmath,amssymb,mathtools}
\usepackage{mathrsfs}
\usepackage{graphicx}
\graphicspath{{figures/}{Paper/figures/}}
\usepackage{tikz}
\usetikzlibrary{arrows.meta,positioning,fit}
\hypersetup{colorlinks=true,linkcolor=scipostdeepblue,citecolor=scipostdeepblue,urlcolor=scipostdeepblue}
\numberwithin{equation}{section}
\allowdisplaybreaks[1]
\newcommand{\K}{\mathcal K}
\newcommand{\D}{\hat{\mathcal D}}

\newcommand{\dd}{\mathrm d}
\newcommand{\ii}{\mathrm i}

\newcommand{\ket}[1]{|#1\rangle}
\newcommand{\mel}[3]{\langle #1|#2|#3\rangle}
\newcommand{\F}{\mathcal F}
\newcommand{\DW}{\text{DW}}
\usepackage{xcolor}
\newcommand{\Hmic}{\widehat{\mathcal H}}
\newcommand{\HH}{\mathcal H}
\newcommand{\sech}{\operatorname{sech}}
\hypersetup{pdftitle={Domain-wall return in the XXZ chain: A hydrodynamic solution},
	pdfauthor={Charles Jordan and Alexander G. Abanov}}
\newcommand{\timeaxisplot}[3]{%
 \resizebox{#1}{!}{%
 \begin{tikzpicture}[inner sep=0pt,outer sep=0pt]
  \node[anchor=south west] at (13bp,0) {\includegraphics[trim=13bp 0 0 0,clip]{#2}};
  \node[rotate=90,font=\normalsize] at (6bp,#3) {$Y=J\tau/R$};
 \end{tikzpicture}}}

\begin{document}
	\begin{center}
		{\Large\bfseries\color{scipostdeepblue}
			Domain-wall return in the XXZ chain:\\ A hydrodynamic solution}
	\end{center}
	
	\begin{center}
		Charles Jordan\textsuperscript{1,*},
		Alexander G. Abanov\textsuperscript{1}
	\end{center}
	
	\begin{center}
		{\small \textbf{1} Department of Physics and Astronomy, Stony Brook University,
		Stony Brook, NY 11794, USA}
		\\
		\textsuperscript{*}\href{mailto:charles.jordan@stonybrook.edu}
		{charles.jordan@stonybrook.edu}
	\end{center}
	
	\section*{\color{scipostdeepblue}Abstract}
	We study the imaginary-time evolution of a domain wall in the XXZ spin chain, imposing the same domain-wall configuration at the initial and final times. Our starting point is the conjecture that at large imaginary times the return amplitude is dominated by a hydrodynamic instanton. Using nonlinear hydrodynamics and the Bethe ansatz, we construct this instanton explicitly for $-1<\Delta<1$ and obtain the density and current throughout the fluctuating region. We show that the resulting height profile uniquely minimizes the hydrodynamic action and that its boundary reproduces the previously known arctic curve. As the domain wall begins to melt, the density and current approach their free-fermion forms despite the interactions, with a scale set by the radius of curvature of the arctic curve at the melting point. This radius also determines the instanton action, providing a direct connection between the local geometry of the arctic curve and the large-imaginary-time asymptotics of the return probability.
	\begingroup
		\value{tocdepth}=1\relax
		\setlength{\cftbeforesecskip}{3pt}
		\renewcommand{\cfttoctitlefont}{\Large\bfseries\color{scipostdeepblue}}
		\tableofcontents
	\endgroup
	\AddToHookNext{env/thebibliography/begin}{\clearpage\phantomsection}
	\clearpage

	\section{Introduction}\label{sec:intro}

	In statistical mechanics, boundary conditions can induce macroscopic spatial
	inhomogeneities that persist in the thermodynamic limit. In many systems, a
	suitably rescaled fluctuating interface approaches a deterministic profile
	known as the \emph{limit shape}. Many exact results are available for
	two-dimensional models, where one can often take advantage of integrability.
	The boundaries separating fluctuating liquid regions from frozen ones are
	called \emph{arctic curves}. A well-known example is the arctic circle in
	random domino tilings of the Aztec diamond~\cite{JPS}. Variational methods
	for determining limit shapes have been developed for random tilings and the
	six-vertex model~\cite{CKP,KO,KOS,PR,RS}.

	In this paper we consider the imaginary-time evolution of the XXZ chain with
	the same domain-wall configuration at times $\tau=\pm T/2$ (all spins down to
	the left of the origin and up to the right). We use the language of particles
	where a particle is a down spin. The height at $(x,\tau)$ in the
	corresponding two-dimensional statistical mechanics problem is the number of
	particles to the right of $x$.

	At anisotropy $\Delta=0$ the particles are free fermions. For large $T$ the
	liquid fills a disk in the $(x,J\tau)$ plane, where $J$ is the exchange
	constant. The density inside the disk depends on time only through the
	half-width $\ell(\tau)$ of the liquid~\cite{Allegra},
	\[
	 \rho(x,\tau)=\frac{1}{\pi}\arccos\frac{x}{\ell(\tau)},\qquad
	 \ell(\tau)=J\sqrt{T^2/4-\tau^2}.
	\]
	We are interested in the changes in both the arctic curve and the density
	profile due to interactions.

	The return amplitude for this problem can be obtained as the Hamiltonian
	limit of the partition function of the six-vertex model with domain-wall
	boundary conditions~\cite{S17}. On a large square, domain-wall boundary
	conditions require the arrows to point inward on two opposite sides and
	outward on the other two. In the disordered regime a finite fraction of the square is occupied by frozen regions even in the thermodynamic limit, and the free energy per vertex differs from the one computed with periodic boundary
	conditions~\cite{KZJ,BF}. Colomo and Pronko~\cite{CP} predicted the arctic
	curve from the emptiness formation probability and Colomo and
	Sportiello~\cite{CS} recovered it using the tangent method. The outer arcs
	were subsequently established rigorously at the ice point~\cite{Aggarwal} and
	for fixed weights $0<a,b\leq c$~\cite{LZ,MV}. For a range of fixed vertex
	weights, a formula for the complete limit shape was announced by
	Bufetov~\cite{Bufetov}. The equal-weight case was proved in Ref.~\cite{BO}
	(see also Ref.~\cite{S20}).

	Taking the Hamiltonian limit of the Colomo--Pronko curve,
	St\'ephan~\cite{S17} obtained the arctic curve for the XXZ chain. From the
	six-vertex free energy he also found the leading (quadratic in $T$) term in
	$\log\mathcal A(T)$, where $\mathcal A(T)$ is the return amplitude. He later
	recovered the curve directly from the spin chain by the tangent
	method~\cite{S22}. Neither calculation gives the density in the liquid.
	Notice that in taking the Hamiltonian limit we change the vertex weights with
	the size of the square so as to keep $T$ fixed and only then let
	$T\to\infty$.

	We use the approach of Refs.~\cite{Abanov,AK,JA} reducing the calculation of
	rare fluctuations to solving nonlinear hydrodynamic equations in imaginary
	time. The bulk equations are the same as in the problem of the emptiness
	formation probability (EFP) for XXZ~\cite{JA} (see also Ref.~\cite{Baweja}
	for rare charge fluctuations). For the EFP we impose an empty interval at one
	time in a liquid half filled at infinity. Here the entire spin configuration
	is prescribed at two times.
	
	We obtain the density and current in the whole liquid for $-1<\Delta<1$. For
	$-1/2\leq\Delta<1$ the tangent planes to our height surface coincide
	with those obtained from Bufetov's formula in the Hamiltonian limit
	(Appendix~\ref{app:vertices}). We establish a one-to-one correspondence
	between the Bethe seas carrying positive current and points in the expanding
	liquid and prove that the solution is the unique minimum of the hydrodynamic
	action, allowing also for variations of the arctic curve.
	
	The density profile at $\tau=0$ differs from the free-fermion profile even if
	distances are measured in units of the half-width of the liquid. However, as
	the wall begins to melt the density profile is again given by an arccosine,
	and the current by a semicircle with its maximum at half filling. The width
	of this current pulse goes to zero but its height diverges in such a way that
	its spatial integral gives the conserved Euclidean Hamiltonian. In this way
	we obtain the action of the instanton from the radius of curvature of the
	arctic curve at one point instead of integrating the action density over the
	whole liquid. The same radius thus determines the leading exponential decay
	of the return probability. This establishes a direct relation between two
	results of St\'ephan~\cite{S17}, the arctic curve and the large-$T$
	asymptotics of the return amplitude.

	\section{Domain-wall return in the XXZ chain and main results}\label{sec:slab}

	\subsection{Formulation of the problem}\label{sec:formulation}

	We set the lattice spacing and $\hbar$ to one. The spin-$1/2$ XXZ Hamiltonian
	is $\Hmic=J\Hmic_0(\Delta)$, with $J>0$, $\hat S^a=\hat\sigma^a/2$ and
	\begin{equation}
		\Hmic_0(\Delta)=\sum_n\left[\hat S^x_n\hat S^x_{n+1}+\hat S^y_n\hat S^y_{n+1}
		+\Delta(\hat S^z_n\hat S^z_{n+1}-\tfrac14)\right],
		\qquad \Delta=\cos\gamma,\quad 0<\gamma<\pi .
		\label{eq:ham}
	\end{equation}
	Both polarized states have zero energy. We count down spins as particles
	($\hat n_x=1/2-\hat S_x^z$). We place the sites at half-integers and the bond
	centers at integers. In the domain-wall state $\ket{\DW}$, all sites to the
	left of the bond at $x=0$ are occupied and all sites to its right are empty.
	We take the infinite-volume limit of an open chain with this wall at
	$\tau=\pm T/2$. The return amplitude and mean occupation are
	\begin{equation}
		\mathcal A(T)=\mel{\DW}{e^{-T\Hmic}}{\DW},\qquad
		\rho_T(x,\tau)=
		\frac{\mel{\DW}{e^{-(T/2-\tau)\Hmic}\,\hat n_x\,e^{-(T/2+\tau)\Hmic}}{\DW}}{\mathcal A(T)} .
		\label{eq:bridge}
	\end{equation}

	Performing a rotation by $\pi$ about the $z$ axis on alternate sites we
	replace $-\Hmic$ by $J\Hmic_0(-\Delta)$ without changing \eqref{eq:bridge}.
	Its off-diagonal matrix elements are nonnegative. Expanding in the hopping
	terms we can then interpret $\mathcal A(T)$ as a partition function of
	nonintersecting paths from the domain wall to itself
	(Appendix~\ref{app:vertices}), and $\rho_T$ as their mean occupation.

	The state $e^{-T\Hmic}\ket{\DW}$ has squared norm $\mathcal A(2T)$. After
	normalization, the probability of finding the original domain wall is
	therefore
	\begin{equation}
	 P_{\rm ret}(T)=\frac{\mathcal A(T)^2}{\mathcal A(2T)} .
	 \label{eq:return-prob}
	\end{equation}
	
	Note that the density $\rho_T(x,0)$ on the middle slice of the slab of width
	$T$ is the expectation value of $\hat n_x$ in the normalized state evolved
	for time $T/2$.
	
	Let $\hat N_x=\sum_{n>x}\hat n_n$ count particles to the right of the bond
	$x$. The current is the net rate of rightward hops through this bond in the
	path ensemble. Using the same averages as in \eqref{eq:bridge},
	\begin{equation}
	 j_T(x,\tau)=\partial_\tau\langle \hat N_x\rangle_{T,\tau}
	            =\langle[\Hmic,\hat N_x]\rangle_{T,\tau}.
	 \label{eq:micro-current}
	\end{equation}
	As the boundary conditions at both ends of the imaginary-time interval are
	the same, reversing the direction of a path gives another path with the same
	weight. The reflection $x\to-x$ accompanied by the interchange of particles
	and holes is also a symmetry. Thus
	\begin{equation}
	 \begin{aligned}
	 \rho_T(x,-\tau)&=\rho_T(x,\tau),& j_T(x,-\tau)&=-j_T(x,\tau),\\
	 \rho_T(-x,\tau)&=1-\rho_T(x,\tau),& j_T(-x,\tau)&=j_T(x,\tau).
	 \end{aligned}
	 \label{eq:reflection}
	\end{equation}
	
	The wall spreads over distances of order $JT$. We take $T\to\infty$
	at fixed $\gamma$ and fixed scaled coordinates
	\[
	X=x/R,\qquad Y=J\tau/R,\qquad R=JT/2 .
	\]
	The free-fermion arctic circle has unit radius in these coordinates. The
	macroscopic density $\rho$ and current $j$ are the limits of $\rho_T$ and
	$j_T$ averaged over $L$ sites and bonds, respectively, centered at $RX$, with
	$L\to\infty$ and $L/R\to0$. The height $u(x,\tau)$ counts the particles to
	the right of $x$, so
	\begin{equation}
	 \dd u=-\rho\,\dd x+j\,\dd\tau,\qquad
	 u(x,-T/2)=u(x,T/2)=\max(-x,0) .
	 \label{eq:height}
	\end{equation}
	The continuity equation $\partial_\tau\rho+\partial_x j=0$ is satisfied
	identically in terms of the height. The two frozen regions correspond to
	$u=-x$ and $u=0$ and the slopes of $u/R$ along $X,Y$ are $-\rho,j/J$.
	
	The height differs from that of the static wall in a spacetime region of area
	of order $RT$. Since the typical action density is of order $J$, we expect an
	action of order $(JT)^2$, with the dominant configuration (instanton) given
	by the minimum of the hydrodynamic action.
	\subsection{Main results}\label{sec:results}

\begin{figure}[!htbp]
		\centering
		\timeaxisplot{.96\linewidth}{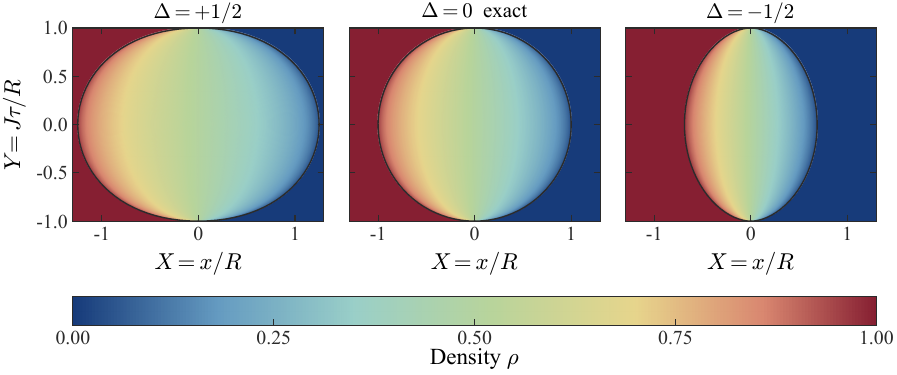}{119bp}
		\caption{Density of down spins as the domain wall melts and reforms.
		Imaginary time runs from bottom to top. The solid lines are the arctic
		curves given by \eqref{eq:edgeS}--\eqref{eq:envelope}. The density
		profiles are obtained from the parametric solution \eqref{eq:liquid-fields},
		which for $\Delta=0$ (middle panel) reduces to the explicit expression
		\eqref{eq:freeprofile}. Numerical details are given in
		Appendix~\ref{app:numerics}.}
		\label{fig:density}
	\end{figure}

	Our solution gives the spacetime coordinates $(X,Y)$ and the local density and
	current $(\rho,j)$ in terms of two real parameters $B,\chi$, specifying the
	endpoints $\pm B+\ii\chi$ of the local Bethe sea in the expanding liquid. In Sec.~\ref{sec:parametric} we
	give two equivalent representations using Fourier series and dressed
	functions. The map to spacetime is one-to-one and the resulting height
	uniquely minimizes the action (Appendices~\ref{app:invertibility}
	and~\ref{app:duration}). The density profiles are shown in
	Fig.~\ref{fig:density}.

    \paragraph{Arctic curve and edge behavior (Secs.~\ref{sec:edge} and \ref{sec:edge-law}).} The boundary of the liquid is obtained as an envelope of its tangent lines, recovering the arctic curve predicted in Refs.~\cite{S17, S22}. Its half-width on the middle slice is
    $$
    X_0=\frac{\pi^2}{\gamma^2}\sin^2\left(\frac{\gamma}{2}\right)-1.
    $$
    Near a regular point of the arctic curve, the density of particles or holes vanishes as the square root of the distance to the curve, with a coefficient determined by the local geometry.
    
	\paragraph{Transferred particle number (Sec.~\ref{sec:transferred-number}).}
	Another measure of the melting by $\tau=0$, besides the width of the liquid,
	is the net number of particles transferred across the origin. It is given by
	the height at the center, and to leading order in $R$ we find
	\begin{equation}
	 N_{\rm tr}=u(0,0)=\int_0^\infty \rho(x,0)\,\dd x
	 =\frac{R\sin\gamma}{2\gamma}.
	 \label{eq:transfer}
	\end{equation}
	For free fermions ($\gamma=\pi/2$) this gives $R/\pi$.

	\paragraph{Melting of the domain wall (Sec.~\ref{sec:contact-profiles}).}
	Let $\mathcal R_{\rm C}$ be the radius of curvature of the
	arctic curve at $\mathrm C=(0,-1)$ in the $(X,Y)$ plane.
	After taking the hydrodynamic limit, let $Y=-1+\delta$ with
	$\delta\downarrow0$. The liquid has half-width
	$X_b\sim\sqrt{2\mathcal R_{\rm C}\delta}$.
	At fixed $\xi=X/\sqrt{2\mathcal R_{\rm C}\delta}$, $-1<\xi<1$,
	\begin{equation}
	 \rho(X,-1+\delta)\ \longrightarrow\ \frac{\arccos\xi}{\pi},\qquad
	 \frac{j(X,-1+\delta)}{J}\sim
	 \frac{1}{\pi}\sqrt{\frac{\mathcal R_{\rm C}}{2\delta}}\sqrt{1-\xi^2}.
	 \label{eq:contact-current}
	\end{equation}
	The dependence on $\xi$ is exactly that for free fermions, and the anisotropy
	enters only through $\mathcal R_{\rm C}$. In interpreting the large values of
	$j$ one should remember that $j$ is a rate in the ensemble of return paths,
	not the expectation value of a real-time current operator.
	\paragraph{Instanton action and return probability (Sec.~\ref{sec:rate}).}
	To find the action $I_*(T)$ on the instanton it is sufficient to calculate
	the Euclidean Hamiltonian $\mathcal E$. Indeed, varying $T$ with the end
	configurations fixed gives $-\partial_T I_*=\mathcal E$, which is independent
	of $\tau$. As we show in Sec.~\ref{sec:rate}, in the limit of
	large positive current the Euclidean Hamiltonian density is asymptotically
	equal to the current itself. We can therefore calculate $\mathcal E$ by
	integrating the current profile \eqref{eq:contact-current} and taking the
	limit $\delta\to0$. Using also $I_*\propto T^2$
	we obtain
	\begin{equation}
	 \boxed{\displaystyle -I_*=\frac{T}{2}\mathcal E
	 =\frac{R^2}{2}\mathcal R_{\rm C}.}
	 \label{eq:action-curvature}
	\end{equation}
	The action is given in terms of the radius of curvature of the arctic curve
	at the initial wall.

	Assuming the local-density approximation for the energy on the middle slice
	(Sec.~\ref{sec:hydro-action}), we obtain $\log\mathcal A(T)=-I_*(T)+o(R^2)$.
	Using $I_*(2T)=4I_*(T)$ in \eqref{eq:return-prob} we obtain
	for the return probability
	\begin{equation}
	 \boxed{\displaystyle
	 \lim_{T\to\infty}\frac{-\log P_{\rm ret}(T)}{R^2}
	 =\mathcal R_{\rm C}
	 =\frac{\sin^2\gamma}{3}\left(\frac{\pi^2}{\gamma^2}-1\right).}
	 \label{eq:tip-rate}
	\end{equation}

	\begin{samepage}
	For free fermions the radius of curvature at the wall coincides
	with the half-width of the liquid at $\tau=0$. In the presence
	of interactions the two lengths can be quite different. For
	the three values of $\Delta$ in Fig.~\ref{fig:density} we have
	\[
	\begin{array}{c|ccc}
	 \Delta & +1/2 & 0 & -1/2 \\ \hline
	 X_0 & 5/4 & 1 & 11/16 \\
	 \mathcal R_{\rm C} & 2 & 1 & 5/16
	\end{array}
	\]
	Thus, for example, for $\Delta=1/2$ the liquid at $\tau=0$ is
	only $25\%$ wider than for free fermions, while the coefficient
	of $R^2$ in $-\log P_{\rm ret}$ is twice as large.
	\end{samepage}
	\section{Hydrodynamics in Bethe-sea coordinates}\label{sec:bethe}
	
	The region of spacetime in which we have to solve the hydrodynamic equations
	is not known in advance. It is convenient to use the hydrodynamic fields as
	coordinates instead of $x,\tau$. For example, at $x=0$ we have $\rho=1/2$ and
	the current decreases monotonically in the lower half of the liquid, so that
	at a given current the time $\tau$ is uniquely defined
	(Appendices~\ref{app:invertibility} and~\ref{app:duration}).
	
	As in the EFP calculation~\cite{JA}, the hodograph transformation reduces the
	nonlinear hydrodynamic equations to a linear elliptic equation (see also
	Ref.~\cite{KP}). Using the endpoints of the Bethe sea as coordinates, we have
	to solve this equation in a half-strip whose dimensions are known
	(Fig.~\ref{fig:strip}).
	\subsection{Hydrodynamic action and conservation laws}\label{sec:hydro-action}

	In the hydrodynamic description $\rho,j$ vary on scales large compared to the
	lattice spacing. Neglecting gradients we have the action $I[u]=\int
	L(\rho,j)\,\dd x\,\dd\tau$, where $L$ is the Hamiltonian limit of the surface
	tension of the six-vertex model~\cite{PR}. We minimize this action subject to
	\eqref{eq:height}. It remains to find $L$ for constant density and current.

	For this purpose let us consider a uniform system on a ring at density $\rho$. We multiply the weight of a hop to the right by $e^p$ and to the left by $e^{-p}$. A configuration of paths with a net number $Q$ of rightward hops acquires a factor $e^{pQ}$. By varying the current-bias parameter $p$ we can change the average current in the system. The generator of evolution with these weights (tilted generator) is
	\[
	K(p)=\frac{J}{2}(e^pT_++e^{-p}T_-)
	+J\Delta\sum_n(\hat n_n-\hat n_n\hat n_{n+1}),
	\]
	where $T_\pm$ are the sums of the right and left hopping operators. On an open chain $Q$ is fixed by the end configurations and the bias can be removed by a similarity transformation. On a ring, however, particles can wind around the system, and $Q$ need not be fixed by the end configurations. The bias then amounts to an imaginary twist in the boundary condition~\cite{Baweja}.
	
	At long imaginary times on the ring the logarithm of the biased partition function divided by the spacetime area tends to the largest real eigenvalue of $K(p)$ per site. We denote its thermodynamic limit at fixed $\rho$ by
	$\HH(\rho,p)$.

	To go to the description at a given current we make a Legendre transformation
	$L(\rho,j)=\sup_p[pj-\HH(\rho,p)]$. Then $j=\HH_p$, $p=L_j$ in the liquid.
	Since $j=u_\tau$, $p$ is the momentum conjugate to the height. The phase
	space form of the action is
	\begin{equation}
	 I[u,p]=\int [p u_\tau-\HH(-u_x,p)]\,\dd x\,\dd\tau .
	 \label{eq:action}
	\end{equation}
	Eliminating $p$ by $j=\HH_p$ in \eqref{eq:action} gives back $I[u]$, which is
	to be minimized (Appendix~\ref{app:duration}). Varying $u,p$ in
	\eqref{eq:action} and using the continuity equation we have
	\begin{equation}
	 j=u_\tau=\HH_p,\qquad \rho_\tau+(\HH_p)_x=0,\qquad p_\tau+(\HH_\rho)_x=0.
	 \label{eq:euler}
	\end{equation}
	The conserved quantity associated with translations in imaginary time is the Euclidean Hamiltonian
	\[
	\mathcal E=\int_{\mathbb R}\HH(\rho,p)\,\dd x
	=\int_{\mathbb R}\bigl[pj-L(\rho,j)\bigr]\,\dd x .
	\]
	On the middle slice ($\tau=0$) the current vanishes and $p=0$. There $\HH(\rho,0)=-e(\rho)$, where $e(\rho)$ is the ground-state energy per site (see Appendix~\ref{app:duration} for the conservation of $\mathcal E$).
	
	To relate the hydrodynamic solution to the microscopic return amplitude we
	assume that the local-density approximation gives the leading contribution
	to the energy on the middle slice. Namely, for the normalized state
	$\ket{\psi_T}$ of \eqref{eq:microenergy} we assume
	\[
	 \langle\psi_T|\Hmic|\psi_T\rangle
	 =\int_{\mathbb R}e(\rho(x,0))\,\dd x+o(J^2T)
	 =-\mathcal E+o(J^2T).
	\]
	The error estimate at fixed anisotropy includes the contributions from
	the regions close to the arctic curve.
	\subsection{Hodograph transformation}\label{sec:hodograph}

	As the particles move to the right before $\tau=0$ we consider $p>0$ (the
	other half follows by time reflection). The current at fixed density is a
	strictly increasing function of $p$ (Appendix~\ref{app:duration}). It is
	therefore equivalent to use $\rho,p$ instead of $\rho,j$ and we will look for
	$x,\tau$ as functions of $\rho,p$.

	There is a simple geometrical meaning of the potential used in the hodograph
	transformation. A plane tangent to the height surface $u(x,\tau)$ has slopes
	$-\rho,j$ and intersects the vertical axis at the height $\Phi=u+\rho
	x-j\tau$. Regarding $\Phi$ as a function of $\rho,p$ and using
	\eqref{eq:height} and $j=\HH_p$, we have
	\begin{equation}
	 \dd\Phi=x\,\dd\rho-\tau\,\dd j
	 =(x-a\tau)\,\dd\rho-b\tau\,\dd p,\label{eq:plane}
	\end{equation}
	where $a=\HH_{\rho p}$, $b=\HH_{pp}$ and $c=\HH_{\rho\rho}$.
	From this equation we express the point of tangency in terms of the
	derivatives of $\Phi$,
	\begin{equation}
	 \tau=-\frac{\Phi_p}{b},\qquad x=\Phi_\rho-\frac{a}{b}\Phi_p .
	 \label{eq:reconstruct}
	\end{equation}
	As $a,b,c$ depend only on the new independent variables,
	the equations \eqref{eq:euler} become linear equations for
	$x$ and $\tau$,
	\begin{equation}
	 x_p=a\tau_p-b\tau_\rho,\qquad x_\rho=a\tau_\rho-c\tau_p .
	 \label{eq:inverse-euler}
	\end{equation}
	Substituting \eqref{eq:reconstruct} gives a single linear
	equation~\cite[Sec.~4]{JA}
	\begin{equation}
	 \Phi_{\rho\rho}+\partial_p(s^2\Phi_p)=0,\qquad s^2=-c/b .
	 \label{eq:hodograph}
	\end{equation}
	Notice that to solve \eqref{eq:hodograph} we do not need the function
	$\HH(\rho,p)$ but only the ratio of its second derivatives, $s^2=-c/b$. For
	the XXZ liquid $b>0$ and $c<0$ (Appendices~\ref{app:invertibility}
	and~\ref{app:duration}), so that the equation for $\Phi$ is elliptic and $L$
	is strictly convex.
	\subsection{Bethe-sea coordinates and separation of variables}\label{sec:sea-coordinates}

	The description in terms of two fields is suggested by the ground state of
	the gapless XXZ chain, where the occupied Bethe quantum numbers form one
	interval. States with several disconnected seas and a finite excess energy
	density are excited states, and their relative weights in imaginary time are
	exponentially small in the product of the size of the region and the time of
	evolution. To describe the current we assume that the dominant eigenstate
	of the tilted generator $K(p)$ is obtained by analytically continuing this
	single sea in the imaginary twist, as in Ref.~\cite[Secs.~5.2 and 5.4]{JA}.
	
	The energy per site of such a sea $\mathcal E_{\rm Bethe}(\rho,q_{\rm c})$ is
	a function of the density and of the center $q_{\rm c}$ of the interval of
	occupied Bethe counting momenta. The latter is the momentum conjugate to the
	height in the real-time formulation. The relation between the real- and
	imaginary-time formulations ($t=-\ii\tau$) is
	\[
	 p=-\ii q_{\rm c},\qquad
	 \HH(\rho,p)=-\mathcal E_{\rm Bethe}(\rho,\ii p).
	\]
	For the EFP we subtracted the energy $e(1/2)$ of the half-filled background
	from $\mathcal E_{\rm Bethe}$. Here both polarized background states already
	have zero energy in \eqref{eq:ham}. This change of reference leaves the bulk
	equations unchanged.

	Let us first recall some of the properties of the sea $[-B,B]$ of particles
	(or holes) in the ground state. In the following we use the
	functions~\cite{DGK}
	\begin{equation}
	 a_1(z)=\frac{\sin\gamma}{\pi(\cosh 2z-\cos\gamma)},\qquad
	 \K(z)=\frac{\sin2\gamma}{\pi(\cosh 2z-\cos2\gamma)},
	 \label{eq:kernel}
	\end{equation}
	where $a_1$ is the bare density of states in rapidity space and $\K$ is the
	two-body scattering kernel. For a function $f(z)$ we denote its dressed
	counterpart by $f^{\rm dr}$ defined by the following integral equation
	\begin{equation}
	 f^{\rm dr}(z)+\int_{-B}^{B} \K(z-z')f^{\rm dr}(z')\,\dd z'=f(z).
	 \label{eq:dressing}
	\end{equation}
	We write $f^{\rm dr}=\D_B f$, where $\D_B=(1+\K_B)^{-1}$ and $\K_B$ is the
	integral operator in \eqref{eq:dressing}. The integral of the root density
	$\varrho=\D_B a_1$ over the sea gives the particle (or hole) density per
	site. The response of all rapidities to changes of the endpoints of the sea
	is accounted for by the dressed charge at the endpoint $Z(B)=(\D_B1)(B)$.

	To allow for a current we change the endpoints to $Q_\pm=\pm B+i\chi$. Since
	the difference of rapidities entering $\K(z-z')$ is not changed, the dressed
	charge $Z$ is still a function of $B$ only. We use the particle sea for
	$0<\chi<\gamma/2$ and the hole sea for $\gamma/2<\chi<\gamma$ with
	$\rho(B,\gamma-\chi)=1-\rho(B,\chi)$. The line $\chi_*=\gamma/2$ corresponds
	to half filling. We use the contour prescription at $i\gamma/2$ of
	Ref.~\cite[Apps.~C and F]{JA}, including the extra residues for
	$\gamma>2\pi/3$. The response of density and counting momenta to variations
	of the endpoints, using dressed velocities~\cite{BCDF,DoyonSea} in imaginary
	time, gives~\cite[Sec.~5]{JA}
	\begin{equation}
	 s(B)=\frac{\pi}{Z(B)^2},\qquad p_\chi=s\rho_B,\qquad p_B=-s\rho_\chi.
	 \label{eq:stream}
	\end{equation}
	At zero bias the square of the dressed charge is the Luttinger parameter
	$K_{\rm L}$, so that $s=\pi/K_{\rm L}$.
	
	For the XXZ chain there is a particularly simple relation
	between the density and current. Let $\varrho_\pm$ and
	$\varepsilon_\pm^{\rm dr}$ denote the root density and dressed energy
	at the two endpoints $Q_\pm$, respectively. We have~\cite[Sec.~10.2]{JA}
	\[
	 \rho_\chi=iZ(\varrho_+-\varrho_-),\qquad
	 j=-\frac{iZ}{2\pi}(\varepsilon_+^{\rm dr}-\varepsilon_-^{\rm dr}).
	\]
	The bare energy $\varepsilon_0=-\pi J\sin\gamma\,a_1$ is
	proportional to the bare density of states. Since the dressing
	is a linear operation, the same relation holds for their
	dressed values, $\varepsilon_\pm^{\rm dr}=-\pi J\sin\gamma\,\varrho_\pm$.
	Combining the last two equations we have~\cite[Eq.~(10.5)]{JA}
	\begin{equation}
	 j(B,\chi)=\frac{J\sin\gamma}{2}\,\partial_\chi\rho(B,\chi)
	 \label{eq:sea-current}
	\end{equation}
	where $B$ is held fixed. We write $h=\sin\gamma$ for the anisotropy factor
	in this relation, which holds independently of the boundary conditions.

	One can eliminate $p$ from \eqref{eq:stream} to obtain an equation for the density in terms of $B,\chi$. It was shown in Ref.~\cite[Sec.~5.5]{JA} that rewriting \eqref{eq:hodograph} in these variables leads to exactly the same equation. Thus we have
	\begin{equation}
	\mathcal L\rho=0,\qquad \mathcal L\Phi=0,\qquad
	\mathcal L=\partial_B(s\partial_B)+\partial_\chi(s\partial_\chi).
	\label{eq:common-strip}
	\end{equation}
	The function $\rho(B,\chi)$ is the same as in the EFP problem, but $\Phi$,
	relating the sea to the spacetime point, is different. Since $s$ depends on
	$B$ only, both equations can be solved by separation of variables. The open
	half-strip covers the states $0<\rho<1$, $p>0$ exactly once
	(Appendix~\ref{app:invertibility}).
	\section{Boundary conditions and solution of the strip equation}\label{sec:contact}
	
	\subsection{Boundary conditions in the half-strip}
	
	Let us find the boundary conditions for $\rho$ and $\Phi$ in \eqref{eq:common-strip}. The boundary correspondence is shown in Fig.~\ref{fig:strip} (we establish it
	for the solution in Appendix~\ref{app:invertibility}). On the two sides
	$\chi=0,\gamma$, corresponding to the right and left halves of $\tau=0$,
	$p=0$ and hence $p_B=0$. From \eqref{eq:stream} and \eqref{eq:plane} we have
	$\rho_\chi=\Phi_\chi=0$ there. The line $x=0$ of half filling is
	$\chi=\chi_*$ with the center O at $B=\infty$.
	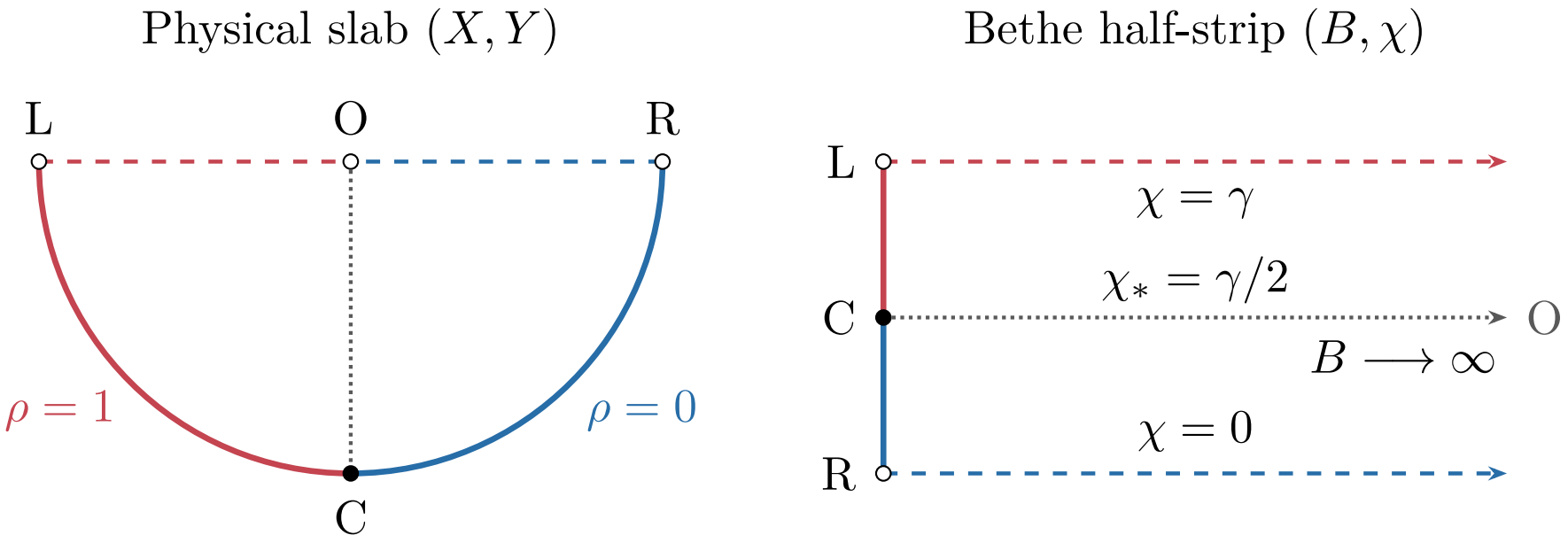
\begin{figure}[htbp]
	 \centering
	 \begin{tikzpicture}[font=\small,scale=.97,>={Stealth[length=4pt]}]
	  \definecolor{fullarc}{HTML}{C44450}
	  \definecolor{emptyarc}{HTML}{276DA8}
	  \tikzset{edge/.style={line width=1.25pt},mid/.style={line width=.85pt,dashed},
	    axisline/.style={densely dotted,black!65,thick}}
	  \node at (0,1) {Physical slab $(X,Y)$};
	  \draw[edge,fullarc] (-2.4,0) arc[start angle=180,end angle=270,radius=2.4];
	  \draw[edge,emptyarc] (0,-2.4) arc[start angle=270,end angle=360,radius=2.4];
	  \draw[mid,fullarc] (-2.4,0)--(0,0);
	  \draw[mid,emptyarc] (2.4,0)--(0,0);
	  \draw[axisline] (0,0)--(0,-2.4);
	  \foreach \xx/\lab in {-2.4/L,0/O,2.4/R}
	    \draw[fill=white] (\xx,0) circle(1.6pt) node[above=2pt] {\lab};
	  \fill (0,-2.4) circle(1.8pt) node[below=2pt] {C};
	  \node[fullarc] at (-2.24,-1.92) {$\rho=1$};
	  \node[emptyarc] at (2.24,-1.92) {$\rho=0$};
	  \begin{scope}[xshift=4.1cm]
	   \node at (2.4,1) {Bethe half-strip $(B,\chi)$};
	   \draw[edge,fullarc] (0,0)--(0,-1.2);
	   \draw[edge,emptyarc] (0,-1.2)--(0,-2.4);
	   \draw[mid,fullarc,->] (0,0)--(4.8,0);
	   \draw[mid,emptyarc,->] (0,-2.4)--(4.8,-2.4);
	   \draw[axisline,->] (0,-1.2)--(4.8,-1.2) node[right] {O};
	   \draw[fill=white] (0,0) circle(1.6pt) node[left=2pt] {L};
	   \draw[fill=white] (0,-2.4) circle(1.6pt) node[left=2pt] {R};
	   \fill (0,-1.2) circle(1.8pt) node[left=2pt] {C};
	   \node at (2.4,-.32) {$\chi=\gamma$};
	   \node at (2.4,-.91) {$\chi_*=\gamma/2$};
	   \node at (2.4,-2.08) {$\chi=0$};
	   \node at (4,-1.5) {$B\longrightarrow\infty$};
	  \end{scope}
	 \end{tikzpicture}
	 \caption{Lower half of the liquid and its image in Bethe-sea coordinates.
	 The solid arcs separate the liquid from the full and empty regions.
	 The dashed segments form the middle slice $Y=0$. The dotted line
	 follows $X=0$ from the initial wall C to the center O. The semicircle
	 illustrates the free-fermion case.}
	 \label{fig:strip}
	\end{figure}
	
	At the boundary of the liquid the sea shrinks to a point ($B=0$). On this
	line $\rho=0$ for $\chi<\chi_*$ and $\rho=1$ for $\chi>\chi_*$. As both
	frozen planes $u=0$ and $u=-x$ pass through the origin, $\Phi=0$ on the
	frozen edges. We have to account separately for the point C at $\chi=\chi_*$,
	where the current is singular. Indeed, differentiating the density step gives
	a delta function of unit weight (Appendix~\ref{app:invertibility}) and by
	\eqref{eq:sea-current}
	\[
	 j(B,\chi)=\frac{Jh}{2}\rho_\chi(B,\chi)
	 \ \longrightarrow\ \frac{Jh}{2}\delta(\chi-\chi_*),
	 \qquad h=\sin\gamma .
	\]
	At C we require $u,x\to0$ and $\tau\to-T/2$ uniformly in the direction of
	approach. Since the integral of $j$ in $\chi$ stays finite, in the singular
	term $-j\tau$ in $\Phi=u+\rho x-j\tau$ we may take $\tau=-T/2$ and obtain
	\begin{equation}
	 \Phi(0,\chi)=\frac{JTh}{4}\,\delta(\chi-\chi_*).
	 \label{eq:wall-source}
	\end{equation}
	We see in particular how the duration of the instanton enters the problem in
	the new variables. We show a posteriori in Appendix~\ref{app:invertibility}
	that $(X,Y)$ does tend to $(0,-1)$ as required. Introducing $\phi=\Phi/R$
	with $R=JT/2$, we summarize the equations and the boundary conditions as
	\begin{equation}
	 \begin{gathered}
	  \mathcal L\rho=\mathcal L\phi=0,\qquad
	  \rho_\chi=\phi_\chi=0\quad(\chi=0,\gamma),\\
	  \rho(0,\chi)=\Theta(\chi-\chi_*),\qquad
	  \phi(0,\chi)=\tfrac h2\delta(\chi-\chi_*),
	 \end{gathered}
	 \label{eq:strip-bvp}
	\end{equation}
	with both functions remaining bounded in the limit
	$B\to\infty$.
	\subsection{Transferred particle number}\label{sec:transferred-number}
	
	Recall from \eqref{eq:transfer} that the net number of particles transferred
	across the origin by $\tau=0$ is $N_{\rm tr}=u(0,0)$. At the center O of
	the liquid we have $x=\tau=0$, so that $\Phi=u=N_{\rm tr}$. Since the
	entire end $B\to\infty$ of the half-strip corresponds to O
	(Fig.~\ref{fig:strip}), we have
	\[
	 \lim_{B\to\infty}\phi(B,\chi)=\frac{N_{\rm tr}}{R}
	\]
	independently of $\chi$.

	To find this limit, consider the average of the potential across the strip,
	\[
	 \bar\phi(B)=\frac{1}{\gamma}\int_0^\gamma\phi(B,\chi)\,\dd\chi.
	\]
	Integrating $\mathcal L\phi=0$ in \eqref{eq:strip-bvp} over $\chi$ and using the Neumann boundary
	conditions we obtain
	\[
	 \frac{\dd}{\dd B}\left[s(B)\frac{\dd\bar\phi}{\dd B}\right]=0.
	\]
	Since $s(B)$ is bounded both from above and from below by positive
	constants~\cite{DGK}, boundedness of $\bar\phi$ requires it to be
	independent of $B$. Thus the average of the potential is the same at
	both ends of the half-strip,
	\[
	 \frac{N_{\rm tr}}{R}=\bar\phi(\infty)=\bar\phi(0)=\frac{h}{2\gamma},
	\]
	where in the last equality we used the boundary condition
	\eqref{eq:strip-bvp}. We therefore obtain
	\[
	 N_{\rm tr}=\int_{-T/2}^0 j(0,\tau)\,\dd\tau
	 =\frac{R\sin\gamma}{2\gamma},
	\]
	in agreement with \eqref{eq:transfer}. Notice that in obtaining
	$N_{\rm tr}$ we have not needed the explicit function $s(B)$.
	\subsection{Solution by separation of variables}\label{sec:strip-modes}
	
	We expand in Fourier modes in the direction transverse to the strip. The
	Neumann wave numbers are $k=nq$ with $q=\pi/\gamma$. For $k>0$ we denote the
	decaying solution of $(sT_k')'=sk^2T_k$ normalized to $T_k(0)=1$ by $T_k(B)$.
	
	Let $t=\chi-\chi_*$. By symmetry the expansion of $\rho-1/2$ contains only
	sines and that of $\phi$ only cosines. Expanding the step and the delta
	function in \eqref{eq:strip-bvp} we obtain
	\begin{equation}
	 \begin{aligned}
	  \rho(B,\chi)
	  &=\tfrac12+\frac2\pi\sum_{n=0}^{\infty}
	  \frac{T_{(2n+1)q}(B)}{2n+1}\sin[(2n+1)qt],\\
	  \phi(B,\chi)
	  &=\frac h{2\gamma}+\frac h\gamma\sum_{n=1}^{\infty}
	  T_{2nq}(B)\cos(2nqt).
	 \end{aligned}
	 \label{eq:modes}
	\end{equation}
	The constant term in the expansion of $\phi$ is precisely the transverse
	average $\bar{\phi}$ (zero mode) calculated in Sec.~\ref{sec:transferred-number}.

	For the particular function $s(B)$ in the XXZ problem one can express
	$T_k(B)$ in terms of dressed functions on the real interval
	$[-B,B]$~\cite[Eq.~(H.5)]{JA},
	\begin{equation}
	 T_k(B)=kZ(B)\widetilde V_k(B)\int_B^\infty\frac{\dd b}{\widetilde V_k(b)^2},\qquad
	 \widetilde V_k(B)=(\D_B\sinh(k\,\cdot))(B).
	 \label{eq:radial-modes}
	\end{equation}
	For free fermions ($\gamma=\pi/2$), $\K=0$, $Z=1$ and the strip equation
	is the Laplace equation, giving $T_k(B)=e^{-kB}$.

	Both $\phi$ and $j$ are singular at C. For later use we introduce the function
	\[
	 U=\phi-j/J
	\]
	and show that the singularities cancel in this combination. Geometrically,
	$U$ is the intercept of the tangent plane with the origin of time shifted
	to $Y=-1$. Reflecting the half-strip in its sides, we obtain a periodic
	strip of width $2\gamma$. The solution with a
	unit delta function as boundary data at $B=0,t=0$ (Poisson kernel) is
	\[
	 P(B,t)=\frac1{2\gamma}+\frac1\gamma\sum_{n\ge1}T_{nq}(B)\cos(nqt).
	\]
	On shifting $t$ by $\gamma$, the odd Fourier components
	change sign. Comparing this series with \eqref{eq:modes}
	and using \eqref{eq:sea-current} we find
	\begin{equation}
	 \phi-\frac jJ=\phi-\frac h2\rho_\chi=h\widetilde P,\qquad
	 \widetilde P(B,\chi)=P(B,t+\gamma).
	 \label{eq:shifted-poisson}
	\end{equation}
	Since the singularity of this new Poisson kernel is outside the original
	half-strip, the function $U$ is regular in the vicinity of C even though
	$\phi$ and $j$ are singular there. It is clear also from its definition that
	$U$ vanishes on the two frozen edges.
	\section{Arctic curve from the boundary response}\label{sec:edge}

	Let us first find the right boundary for $\tau<0$. Since $u$ counts particles
	to the right of $x$ and the paths cannot cross, contours of constant height
	can be thought of as particle trajectories on the hydrodynamic scale. From
	\eqref{eq:height} their slope is $\dd X/\dd Y=j/(J\rho)$.

	On approaching the right arctic curve the density goes to zero. The hopping
	weights for an isolated particle are $Je^{\pm p}/2$ and the diagonal element
	of the generator is $J\Delta$, independent of $p$. Thus at small density and
	finite $p$ we have
	\[
	 \HH(\rho,p)=J\rho(\cosh p+\Delta)+o(\rho),\qquad
	 m\equiv\lim_{\rho\to0}\frac{j}{J\rho}=\sinh p .
	\]
	In particular, the velocity of the edge in units of $J$ is the velocity of a
	single particle (see Appendix~\ref{app:invertibility}).
	\begin{figure}[!t]
		\centering\includegraphics[width=.75\linewidth]{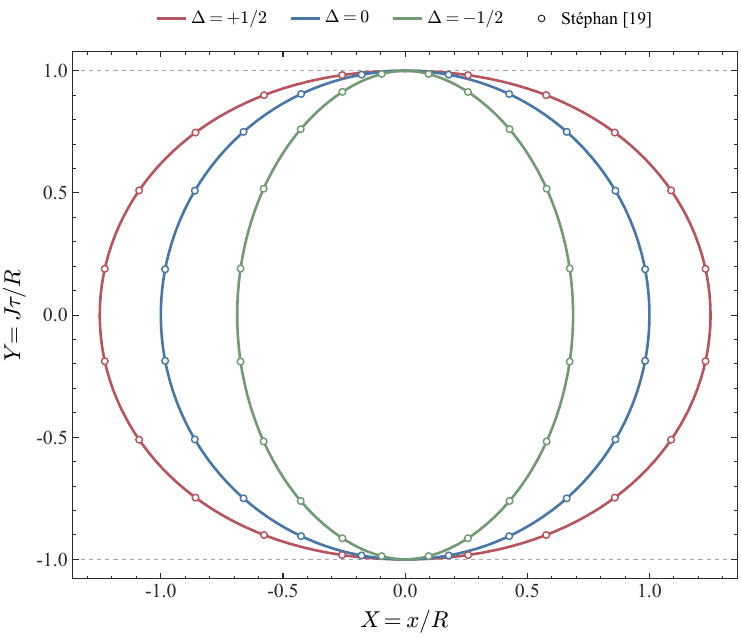}
		\caption{Frozen boundaries in the physical slab, with $X=2x/(JT)$ and $Y=2\tau/T$. From outside to inside, the solid lines are the hydrodynamic envelopes at $\Delta=+1/2,0,-1/2$. Their half-widths at $\tau=0$ are $5/4,1,11/16$. Open circles show St\'ephan's tangent-method result~\cite{S22}. The dashed lines mark the wall times.}
		\label{fig:curve}
	\end{figure}

	We recover this result from the Bethe sea as follows. On $B=0$,
	$0\leq\chi<\chi_*$ the dressing disappears and $\rho_B=2a_1(i\chi)$, $p_B=0$.
	With $v=\chi_*-\chi$ we integrate $p_\chi=\pi\rho_B$ from $p(0,0)=0$ and
	obtain
	\begin{equation}
	 e^p=\frac{\sin(\gamma-v)}{\sin v},\qquad
	 \frac{\dd p}{\dd v}=-\frac{h}{\sin v\sin(\gamma-v)}.
	 \label{eq:edgep}
	\end{equation}
	The small-$B$ expansion $\rho=2Ba_1(i\chi)+O(B^2)$ is analytic away from C. By \eqref{eq:sea-current} and \eqref{eq:edgep},
	\[
	\lim_{B\downarrow0}\frac{j}{J\rho}
	=\frac h2\partial_\chi\log a_1(i\chi)=\sinh p(0,\chi).
	\]
	Thus we recover the expression for $m$. At finite $p$ the variables $\rho,p$
	are regular up to the edge and $a=\HH_{\rho p}=Jm$. From \eqref{eq:plane}
	we have $\phi_\rho=X-mY$ at the edge. Since $m=\dd X/\dd Y$ is the slope
	of the arctic curve at this point, the equation of the tangent line is
	\begin{equation}
	 X-mY=S(m),\qquad
	 S(m)=\phi_\rho=\frac{\phi_B}{\rho_B}\bigg|_{B=0}.
	 \label{eq:support}
	\end{equation}
	The slope of this tangent line for a given $p$ does not depend on the
	interaction. The effect of the interaction is contained in the position
	$X=S(m)$ at which the line intersects $Y=0$.
	
	To calculate $S(m)$ we need only the inward normal derivative $\phi_B$
	at the boundary $B=0$. Since $T_k(0)=1$, the outward normal derivative
	$-T_k'(0)$ gives the \emph{boundary response} $D(k)$ to a Fourier mode
	of unit amplitude. We have~\cite[Eq.~(7.1)]{JA}
	\begin{equation}
	 D(k)=-T_k'(0)=k\left[1+\int_{\mathbb R}\K(z)e^{-k|z|}\,\dd z\right].
	 \label{eq:response}
	\end{equation}
	For free fermions $D(k)=k$. The second term in the brackets accounts for
	the interaction. The boundary values of $\phi$ are given in
	\eqref{eq:strip-bvp}. Multiplying each nonconstant Fourier coefficient
	in \eqref{eq:modes} at $B=0$ by $-D(k)$ gives the corresponding
	coefficient of $\phi_B$ and thus determines the intercept $S(m)$
	through \eqref{eq:support}.
	We perform the summation in Appendix~\ref{app:response} and the resulting
	expression for the intercept is ($q=\pi/\gamma$)
	\begin{equation}
	 S(\sinh p)=q^2\frac{\sin v\sin(\gamma-v)}{\sin^2(q v)}-\cosh p .
	 \label{eq:edgeS}
	\end{equation}
	To obtain the arctic curve we have to find the envelope of the family of
	lines \eqref{eq:support}. Indeed, differentiating this equation with respect
	to $m$ and using $\dd X=m\,\dd Y$, we obtain
	\begin{equation}
	 Y=-S'(m),\qquad X=S(m)-mS'(m).
	 \label{eq:envelope}
	\end{equation}
	As $v$ varies from $\gamma/2$ to zero, the right arc goes from $(X_0,0)$ with
	$X_0=q^2\sin^2(\gamma/2)-1$ to C. The other arcs follow by reflection. We
	have $S''(m)>0$ for all finite $m$ (Appendix~\ref{app:invertibility}), i.e.,
	a strictly convex arctic curve. For $\gamma=\pi/2$ the tangents
	\eqref{eq:support} are $X-Y\sinh p=\cosh p$, the tangents to the unit circle.

	Near the initial wall the tangent becomes parallel to the $X$ axis
	($m\to\infty$). From \eqref{eq:edgeS} we have $S(m)=m+\mathcal R_{\rm
	C}/(2m)+O(m^{-2})$ (Appendix~\ref{app:response}), where
	\[
	 \mathcal R_{\rm C}=\frac{\sin^2\gamma}{3}
	 \left(\frac{\pi^2}{\gamma^2}-1\right).
	\]
	Substituting this asymptotic form in \eqref{eq:envelope}, we find
	$X_b^2\sim2\mathcal R_{\rm C}(1+Y)$ and see that $\mathcal R_{\rm C}$ is the
	radius of curvature at the point C.

	In Appendix~\ref{app:response} we compare the tangents with the straight
	lines along which the outermost particle leaves the liquid in St\'ephan's
	calculation~\cite{S22}. The two calculations give the same intercept $S(m)$
	at each $m$, and hence the same arctic curve (Fig.~\ref{fig:curve}).
	\section{Density and current in the liquid}\label{sec:density}

	\subsection{Parametric solution in the liquid}\label{sec:parametric}

	In Sec.~\ref{sec:edge} we obtained the arctic curve as the envelope of
	the family of straight lines $X-mY=S(m)$. Inside the liquid we obtain
	a similar equation,
	\begin{equation}
	 X-VY=W,\qquad V=\frac h2\,\frac{G[\partial_\chi\rho]}{G[\rho]},\qquad
	 W=\frac{G[\phi]}{G[\rho]},
	 \label{eq:inverse}
	\end{equation}
	where $G[f]=\partial_B f+i\partial_\chi f$ and $h=\sin\gamma$.
	The functions $\rho$ and $\phi$ are given by \eqref{eq:modes} and
	\eqref{eq:radial-modes}.

	Equation~\eqref{eq:inverse} is the generalized hodograph form of the
	solution, with $V$ one of the two complex conjugate characteristic
	velocities in units of $J$. At the empty edge the two velocities
	coincide, $V,\bar V\to m$, and $W,\bar W\to S(m)$
	[Eq.~\eqref{eq:inv-edge}]. Equation~\eqref{eq:inverse} then reduces
	to the tangent equation \eqref{eq:support}. The arctic curve can thus
	be viewed as a caustic, the envelope of the family of real lines
	obtained in this limit. Inside the liquid the real and imaginary parts
	of \eqref{eq:inverse} give two equations that uniquely determine $X$ and $Y$.
	Thus
	\begin{equation}
	 \boxed{\begin{aligned}
	 Y&=-\frac{\operatorname{Im}W}{\operatorname{Im}V},&
	 X&=\operatorname{Re}W+Y\operatorname{Re}V,\\
	 \rho(X,Y)&=\rho(B,\chi),&
	 j(X,Y)&=\frac{Jh}{2}\,\partial_\chi\rho(B,\chi).
	 \end{aligned}}
	 \label{eq:liquid-fields}
	\end{equation}
	\noindent
	In Appendix~\ref{app:invertibility} we show that $G[\rho]\ne0$,
	$\operatorname{Im}V>0$ and that the point $(X,Y)$ sweeps out the lower half
	of the liquid exactly once as $(B,\chi)$ varies in the strip. Thus, to find
	the fields at a prescribed spacetime point, one can invert the first line of
	\eqref{eq:liquid-fields} to determine $(B,\chi)$ and then evaluate the second
	line. We recover the boundary correspondence of Fig.~\ref{fig:strip}. The
	upper half follows from \eqref{eq:reflection}.
	
	The height is $u/R=\phi-\rho X+Yj/J$ in the liquid and is continued by the
	two frozen planes outside. In proving minimality we also vary the shape of
	the liquid region. To this end we extend the conservation law for $p$ into
	the frozen regions by choosing appropriate supporting planes of $L(\rho,j)$
	(Appendix~\ref{app:duration}).
	Integrating the convexity inequality for $L$ gives $I[u]\geq I[u_*]$ for any
	admissible height with equality only for $u_*$.

	The numerical evaluation of the modes $T_k$ is described in
	Appendix~\ref{app:numerics}.
	\paragraph{Derivation.}
	Let us derive \eqref{eq:inverse} following Ref.~\cite[Eqs.~(4.10) and~(10.4)]{JA}. From \eqref{eq:plane}, $\dd\phi=X\,\dd\rho-Y\,\dd(j/J)$, and using the complex derivative $G=-2\partial_{Q_-}$ (at fixed $Q_+$) we have
	\[
	G[\phi]=XG[\rho]-YG[j]/J .
	\]
	Dividing by $G[\rho]$ and substituting $j$ from \eqref{eq:sea-current} we reproduce \eqref{eq:inverse}.
	
	The meaning of $V$ can be seen from \eqref{eq:stream}, which gives
	$G[p]=isG[\rho]$. Then $JV=G[j]/G[\rho]=a+isb$ is one of the characteristic
	velocities of \eqref{eq:euler}. The function $V$ is a property of the local
	liquid and $W$ depends on the boundary conditions.

	\paragraph{Direct representation in terms of dressed functions.}
	The Fourier representation is convenient for the analytical study of the
	solution. Alternatively, one can calculate the density, current and
	spacetime coordinates directly in terms of dressed functions, without
	solving the radial equations or summing Fourier series. For
	$0<\chi<\chi_*$ we introduce the notation
	\[
	 \mathcal I_{B,\chi}[g]=\int_{-B}^B
	  [\D_B\,g(\cdot+\ii\chi)](z)\,\dd z,\qquad
	 g_\pm^{\rm dr}=[\D_B\,g(\cdot+\ii\chi)](\pm B)
	\]
	for the integral over the sea and the values at its endpoints of a function $g$ dressed on the interval $[-B,B]$ after a shift by $i\chi$. We will need these quantities for the functions $a_1(z)$, $a_1'(z)$ and
	\[
	f_\gamma(z)=\partial_\gamma a_1(z)+\frac{q^2}{2\pi}\sech^2(qz),
	\qquad q=\frac{\pi}{\gamma}.
	\]
	Here both differentiations (in $z$ and in $\gamma$ at fixed $z$) are done before dressing. In this notation
	\begin{equation}
	 \rho=\mathcal I_{B,\chi}[a_1],\qquad
	 \frac{j}{J}=\frac{\ii h}{2}\mathcal I_{B,\chi}[a_1'],\qquad
	 \phi=h\mathcal I_{B,\chi}[f_\gamma].
	 \label{eq:direct-fields}
	\end{equation}
	The first relation is the Bethe-ansatz expression for the density and the
	second follows from it by differentiation in $\chi$ using
	\eqref{eq:sea-current}. The function $f_\gamma$ in the third is chosen so
	that $\phi$ gives the correct intercept at the edge,
	$hf_\gamma(i\chi)/a_1(i\chi)=S(\sinh p)$ (Appendix~\ref{app:vertices}).

	To find $X,Y$ we need only the values of the dressed functions at one of the
	endpoints, $Q_-=-B+\ii\chi$. Indeed, as shown in Appendix~\ref{app:vertices},
	$G[\mathcal I_{B,\chi}[g]]=2Z(B)g_-^{\rm dr}$. Substituting this relation in
	\eqref{eq:inverse} we see that $Z(B)$ cancels and obtain
	\begin{equation}
	 \boxed{V=\frac{\ii h}{2}\frac{(a_1')_-^{\rm dr}}{(a_1)_-^{\rm dr}},
	 \qquad W=h\frac{(f_\gamma)_-^{\rm dr}}{(a_1)_-^{\rm dr}}.}
	 \label{eq:direct-vw}
	\end{equation}
	These expressions with \eqref{eq:liquid-fields} give the lower right
	quarter for $0<\gamma<\pi$; reflection \eqref{eq:reflection} gives the
	other quarters. At $X=0$ take $\chi\uparrow\chi_*$ at fixed $B$ or use
	\eqref{eq:modes}.
	\subsection{Density and current profiles}

	\begin{figure}[!b]
	    \centering
	    \includegraphics[width=\linewidth]{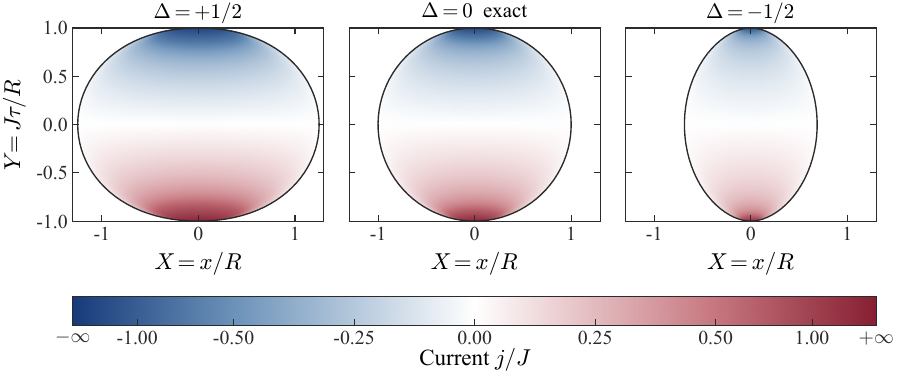}
	    \caption{Particle current $j/J$ for the anisotropies in Fig.~\ref{fig:density}.
	    Red indicates rightward flow and blue leftward flow. The current vanishes
	    outside the arctic curve (solid line) and on the middle slice.
	    The current profiles are obtained from the parametric solution
	    \eqref{eq:liquid-fields}, which for $\Delta=0$ (middle panel) reduces
	    to the explicit expression \eqref{eq:freecurrent}. The common color
	    scale is linear for $|j/J|\le 1/2$ and compresses larger magnitudes
	    near the contacts.}
	    \label{fig:current}
	\end{figure}

	For free fermions ($\Delta=0$), the half-width of the sea
	of occupied momenta is $r=\pi\rho$. Denote its complex
	endpoint by $k=r+ip$. In this case
	$\HH=(J/\pi)\sin r\cosh p$ and the function
	$\Phi=(R/J)\HH$ (Appendix~\ref{app:free}). It follows that
	$V=i\sin\bar k$ and $W=\cos\bar k$. The complex conjugate
	of \eqref{eq:inverse} gives a familiar equation for $k$,
	\[
	 X+iY\sin k=\cos k .
	\]
	Equating real and imaginary parts we find
	\begin{equation}
	 Y=-\tanh p,\qquad X=\cos r\,\sech p .
	 \label{eq:freemap}
	\end{equation}
	Here the bias depends only on time. Inside $X^2+Y^2<1$, $\rho=r/\pi$ and
	$j=(J/\pi)\sin r\sinh p$ give
	\begin{align}
	 \rho(X,Y)&=\frac1\pi\arccos\frac{X}{\sqrt{1-Y^2}},
	 \label{eq:freeprofile}\\
	 j(X,Y)&=-\frac{J}{\pi}\frac{Y\sqrt{1-X^2-Y^2}}{1-Y^2}.
	 \label{eq:freecurrent}
	\end{align}
	The density agrees with the microscopic limit of the discrete Bessel
	kernel~\cite[Apps.~A.1 and A.3]{Allegra} (Appendix~\ref{app:free}).
	At $X=0$ the current is $-JY/(\pi\sqrt{1-Y^2})$. Its integral over
	$-T/2<\tau<0$ gives $R/\pi$, in agreement with \eqref{eq:transfer}.

\begin{figure}[!t]
		\centering
		\includegraphics[width=.96\linewidth]{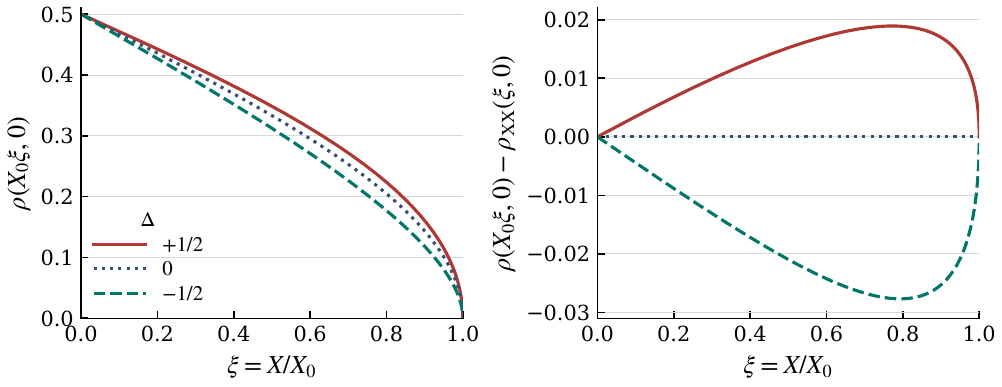}
		\caption{Density profiles at $\tau=0$ for $\Delta=1/2,0,-1/2$
		as functions of the rescaled position $\xi=X/X_0$ (left) and
		their deviations from the free-fermion profile
		$\rho_{\rm XX}(\xi,0)=\arccos(\xi)/\pi$ (right).
		Only the right half of the liquid is shown. The left half follows
		by particle-hole symmetry.}
		\label{fig:midtime}
	\end{figure}

	Interactions change not only the width but also the shape of the density
	profile. On the middle slice the mean density in the right half of the
	liquid follows from \eqref{eq:transfer},
	\[
	 \frac1{X_0}\int_0^{X_0}\rho(X,0)\,\dd X=\frac{\sin\gamma}{2\gamma X_0},
	\]
	where $X_0=S(0)$ is the half-width of the liquid at $Y=0$.
	For $\Delta=1/2,0,-1/2$ these averages are $0.331$,
	$0.318$ and $0.301$, respectively. The corresponding
	density profiles are shown in Fig.~\ref{fig:midtime} with
	$X$ measured in units of $X_0$.

	The free-fermion solution \eqref{eq:freeprofile} is self-similar.
	Rescaling the horizontal coordinate by the instantaneous half-width of
	the liquid removes all time dependence from the density. Interactions
	break this self-similarity. Indeed, near
	the initial wall the same mean density is $1/\pi$ independently of $\gamma$
	(see \eqref{eq:contact-current}), whereas at $Y=0$ it is different from
	$1/\pi$ for all $\gamma\ne\pi/2$ (Appendix~\ref{app:response}).

	The current (Fig.~\ref{fig:current}) is concentrated near the two walls,
	as we discuss in Sec.~\ref{sec:contact-profiles}.
	\subsection{Density near the arctic curve}\label{sec:edge-law}

	Let us fix $Y$, $-1<Y\leq0$, and find the density near the right edge
	$X_b(Y)$ with slope $m=\dd X_b/\dd Y$. At finite $m$ we have $S''(m)>0$
	(Appendix~\ref{app:invertibility}). We use the intercept of the tangent plane
	at the time $Y$ rather than at $Y=0$,
	\[
	 F(\rho,p;Y)=\phi+Y\frac jJ .
	\]
	In particular, at $Y=0$ we recover $\phi$, while at $Y=-1$ we obtain
	the function $U$ introduced in Sec.~\ref{sec:strip-modes}.
	At the point $(\rho,p)$ corresponding to $(X,Y)$, Eq.~\eqref{eq:plane} gives $F_p=0$ and $X=F_\rho$. Since
	$j\propto\rho_\chi$ is also a solution of the strip equation, $F$ satisfies
	\eqref{eq:hodograph} and we can calculate it perturbatively in $\rho$. From
	\eqref{eq:support} and $j_\rho(0,p)=J\sinh p$ we know $F$ and its first
	derivative at $\rho=0$,
	\[
	 F(0,p;Y)=0,\qquad F_\rho(0,p;Y)=S(\sinh p)+Y\sinh p\equiv A(p).
	\]
	The coordinates $\rho,p$ are regular in the limit $B=0$
	since $p_\chi=\pi\rho_B>0$ and $p_B=\rho_\chi=0$. From
	\eqref{eq:hodograph} and its $\rho$ derivative at $\rho=0$
	where $s=\pi$, we find $F_{\rho\rho}=0$ and
	$F_{\rho\rho\rho}=-\pi^2 A''(p)$. Then
	\[
	 F=\rho A(p)-\frac{\pi^2}{6}\rho^3 A''(p)+O(\rho^4).
	\]
	On the boundary $p_b=\operatorname{arsinh}m$ we have
	$A'(p_b)=0$ by \eqref{eq:envelope}, $A(p_b)=X_b$,
	and $A''(p_b)=(1+m^2)S''(m)>0$. Thus, from $F_p=0$
	we find $p=p_b+O(\rho^2)$. Substituting this into
	$X=F_\rho$ we obtain
	\begin{equation}
	 \rho(X,Y)\sim\frac1\pi
	 \sqrt{\frac{2[X_b(Y)-X]}{(1+m^2)S''(m)}}\qquad (X\uparrow X_b(Y)).
	 \label{eq:arc-edge}
	\end{equation}
	In terms of the curvature $\kappa$, $\kappa^{-1}=(1+m^2)^{3/2}S''(m)$, the
	result is $\pi^2\rho^2\sim2\kappa\sqrt{1+m^2}(X_b-X)$. The distance $X_b-X$
	is measured at fixed time (the normal distance is asymptotically
	$(X_b-X)/\sqrt{1+m^2}$). The other edges follow from \eqref{eq:reflection},
	with particle density replaced by hole density at the full edge. The ratio
	$j/(J\rho)$ tends to $m$ at the empty edge.

	For example, on the middle slice $m=0$ and we obtain from
	\eqref{eq:edgeS}
	\begin{equation}
	 \rho(X,0)\sim\frac1\pi\sqrt{\frac{2(X_0-X)}{S''(0)}},\qquad
	 S''(0)=\frac{\pi^2}{2\gamma^2}\tan^2(\gamma/2)X_0-1 .
	 \label{eq:mid-edge}
	\end{equation}
	Here $S''(0)>0$ throughout the gapless regime
	(Appendix~\ref{app:response}). For free fermions $S(m)=\sqrt{1+m^2}$, and
	\eqref{eq:arc-edge} agrees with \eqref{eq:freeprofile} near the edge.

	\subsection{Density and current near the initial wall}\label{sec:contact-profiles}

	In the limit $B\to0$ the dressing disappears, $Z\to1$ and $s\to\pi$. However,
	a small sea does not necessarily imply a small density. Indeed, at C the sea
	shrinks onto the pole $i\gamma/2$ of $a_1(z)$ in \eqref{eq:kernel}. The
	growth of the density of states compensates for the shrinking of the interval
	and, depending on the direction of approach to C, the density tends to an
	arbitrary value between zero and one.

	We introduce polar coordinates in the vicinity of C,
	\[
	 B=r\sin\theta,\qquad \chi-\chi_*=-r\cos\theta,\qquad 0<\theta<\pi .
	\]
	Since $s(B)\to\pi$ as $B\to0$, the strip equation reduces to Laplace's
	equation to leading order in $r$. On this scale the strip becomes a
	half-plane. The boundary condition for the density is zero at
	$\theta=0$ and one at $\theta=\pi$. Hence $\rho$ is linear in $\theta$ and
	from \eqref{eq:sea-current} we find (Appendix~\ref{app:invertibility})
	\[
	 \rho\simeq\frac{\theta}{\pi},\qquad
	 \frac jJ\simeq\frac{h\sin\theta}{2\pi r}.
	\]
	Thus the density remains finite while the current diverges as $1/r$ at
	any fixed $0<\theta<\pi$.

	To find $X,\delta=1+Y$ we use the regular function $U=\phi-j/J$ of
	Sec.~\ref{sec:strip-modes}. As $U$ vanishes at $B=0$, near C we have
	$U\simeq\lambda r\sin\theta$, $\lambda=\partial_B U(0,\chi_*)$. Comparing the
	coefficients of $\dd r$ and $\dd\theta$ in $\dd
	U=X\,\dd\rho-\delta\,\dd(j/J)$ to leading order we obtain
	\[
	 \delta\simeq\frac{2\pi\lambda}{h}\,r^2,\qquad
	 X\simeq 2\pi\lambda r\cos\theta .
	\]
	We see that the constant $\lambda$ has a geometrical meaning. Near the
	initial wall the arctic curve is a parabola $X_b^2\sim2\mathcal R_{\rm
	C}\delta$ and for the tangents to this part of the curve we have
	$S-m=X_b-m\delta\sim\mathcal R_{\rm C}/(2m)$. But on the line $B=0$ on the
	empty side, $S-m=U_B/\rho_B$ [Eq.~\eqref{eq:inv-edge}]. Using $m/\rho_B\to\pi
	h/2$ which follows from \eqref{eq:edgep}, we obtain the relation $\mathcal
	R_{\rm C}=\pi h\lambda$.

	In terms of $\mathcal R_{\rm C}$ the two asymptotics become
	\[
	 \frac{X}{\sqrt{2\mathcal R_{\rm C}\delta}}\ \longrightarrow\ \cos\theta,
	 \qquad
	 \frac{h}{2r}\sim\sqrt{\frac{\mathcal R_{\rm C}}{2\delta}} .
	\]
	Thus at fixed $\xi=X/\sqrt{2\mathcal R_{\rm C}\delta}$ inside the liquid,
	$\theta\to\arccos\xi$ and we reproduce \eqref{eq:contact-current}. The only
	dependence on the interaction in these profiles is in the scale $\mathcal
	R_{\rm C}$. The profiles at the final wall follow by time reflection.
	\section{Instanton action and the curvature of the arctic curve}\label{sec:rate}

	Having found the density and current one can, in principle, calculate the
	action by integrating over the whole liquid. There is a simpler way of doing
	the calculation. Varying $I_*(T)=I[u_*]=\min_u I[u]$ with respect to the
	duration $T$, with fixed end configurations, gives minus the conserved
	Euclidean Hamiltonian (Appendix~\ref{app:duration}). Also, $x,\tau,u$ scale
	in the same way with $T$ and the slopes of the height surface do not change.
	Thus the action is quadratic in $T$ and we have
	\begin{equation}
	 -\partial_T I_*=\mathcal E,\qquad
	 \mathcal E=\int_{\mathbb R}\HH(\rho,p)\,\dd x,\qquad
	 -I_*=\frac{T}{2}\mathcal E .
	 \label{eq:duration-energy}
	\end{equation}
	One could compute $\mathcal E$ by integrating $-e(\rho(x,0))$ on the line
	$\tau=0$. Instead, let us calculate the energy of the same liquid as its
	spatial width goes to zero near the initial wall. In the polar coordinates of
	Sec.~\ref{sec:contact-profiles}, $p=\log(h/r)+o(1)$ uniformly in angle
	(Appendix~\ref{app:invertibility}). Conversely, by invertibility, at fixed
	$0<\rho<1$ large $p$ is attained near the contact point C
	(Fig.~\ref{fig:strip}). Using the asymptotics of the density and current
	obtained in Sec.~\ref{sec:contact-profiles}, we find
	\[
	 \HH_p(\rho,p)=j\sim\frac{J}{2\pi}e^p\sin(\pi\rho),
	 \qquad p\to+\infty,
	\]
	uniformly on compact subintervals of $0<\rho<1$. Because of the exponential
	dependence on $p$, integration at fixed $\rho$ gives
	\[
	 \HH(\rho,p)\sim j.
	\]

	In estimating the energy close to the two edges we use $|j|\leq CJe^{|p|}$
	(Appendix~\ref{app:duration}). Integrating in $p$ and using boundedness of
	$\HH(\rho,0)$ gives the same bound for $|\HH|$ with a different constant.
	Since $\delta\leq Cr^2$ and $e^p=O(1/r)$ (Appendix~\ref{app:invertibility}),
	we have
	\[
	\frac{\sqrt\delta}{J}\bigl(|j|+|\HH|\bigr)\le C .
	\]
	In particular, the action density $pj-\HH$, although singular at the wall, is
	integrable. Indeed, the width of the liquid is of order $R\sqrt\delta$ and
	$|p|=O(1+|\log\delta|)$. The contribution from $0<\delta<\delta_0$ to the action is $O(R^2\delta_0(1+|\log\delta_0|))$.
	
	In the coordinate $\xi=X/\sqrt{2\mathcal R_{\rm C}\delta}$ the liquid tends
	to the interval $[-1,1]$. Both $\HH$ and $j$ vanish outside the liquid, and by the above bound we can take $\delta\to0$ under their integrals. Integrating the semicircle in
	\eqref{eq:contact-current} we find
	\begin{equation}
	 \frac{\mathcal E}{JR}
	 =\lim_{\delta\downarrow0}\int_{\mathbb R}
	 \frac{j(X,-1+\delta)}{J}\,\dd X
	 =\frac{\mathcal R_{\rm C}}{2}.
	 \label{eq:contact-energy}
	\end{equation}
	Thus, as the wall begins to melt, the entire conserved energy is
	concentrated in a shrinking region around the origin and is given by
	the area under the semicircular current pulse.

	One can also calculate the energy on the line $\tau=0$ without finding the
	density on that line. Indeed, using Green's identity in the half-strip in
	Appendix~\ref{app:green}, we express $\mathcal E/(JR)=\pi h\lambda/2$ in
	terms of the normal derivative of $U$ at C, in agreement with
	\eqref{eq:contact-energy}.

	Combining \eqref{eq:duration-energy} and \eqref{eq:contact-energy} we obtain
	our result for the action. We can also write this result in terms of the
	function $S(m)$ describing the tangents to the arctic curve,
	\begin{equation}
	 \boxed{\displaystyle
	 -\frac{I_*}{R^2}=\frac{\mathcal E}{JR}
	 =\lim_{m\to\infty}m\,[S(m)-m]=\frac{\mathcal R_{\rm C}}{2}.}
	 \label{eq:action-intercept}
	\end{equation}
	In particular, for the XXZ chain
	\begin{equation}
	 -I_*=\frac{(JT)^2}{24}\sin^2\gamma
	 \left(\frac{\pi^2}{\gamma^2}-1\right).
	 \label{eq:rate}
	\end{equation}

	To relate \eqref{eq:rate} to the return amplitude, let us differentiate the
	logarithm of \eqref{eq:bridge} with respect to $T$. We obtain minus the
	energy of the normalized state evolved for time $T/2$,
	\begin{equation}
	 \partial_T\log\mathcal A(T)=-\langle\psi_T|\Hmic|\psi_T\rangle,\qquad
	 \ket{\psi_T}=\frac{e^{-T\Hmic/2}\ket{\DW}}{\sqrt{\mathcal A(T)}} .
	 \label{eq:microenergy}
	\end{equation}
	There is also an exact microscopic relation between the logarithmic
	derivative of the return amplitude and the current through the central
	bond at the initial wall.
	Indeed, $\Hmic\ket{\DW}$ is a sum of the original configuration (with
	coefficient $-J\Delta/2$) and a configuration with one particle moved across
	the origin. Then $\hat N_0\ket{\DW}=0$ and $\hat
	N_0\Hmic\ket{\DW}=(\Hmic+J\Delta/2)\ket{\DW}$, and from
	\eqref{eq:micro-current} we obtain, for arbitrary $T$,
	\[
	 \partial_T\log\mathcal A(T)=\frac{J\Delta}{2}+j_T(0,-T/2+0^+).
	\]
	Using the local-density approximation of Sec.~\ref{sec:hydro-action}
	and \eqref{eq:contact-energy} we obtain
	$j_T(0,-T/2+0^+)/(JR)\to\mathcal R_{\rm C}/2$. Thus the microscopic current
	through a single bond at the initial wall gives the same leading coefficient
	as the spatial integral of the emerging hydrodynamic current pulse. In the
	microscopic calculation the current is evaluated at the initial wall before
	taking $T\to\infty$. In \eqref{eq:contact-energy}, by contrast, we first take
	the hydrodynamic limit at fixed $\delta>0$ and only then let $\delta\downarrow0$.

	We integrate \eqref{eq:microenergy} using $\langle\psi_T|\Hmic|\psi_T\rangle=-\mathcal E+o(J^2T)$ and \eqref{eq:duration-energy} to obtain
	\[
	\log\mathcal A(T)=-I_*(T)+o(R^2).
	\]
	The sign of $I_*$ is related to our choice of the zero of energy in which the
	static wall has zero action. The leading term in $\log\mathcal A(T)$ is
	precisely the one obtained by St\'ephan~\cite[Eq.~(17)]{S17} (his
	$\gamma,\tau$ are our $\pi-\gamma,JT$).

	Conversely, taking St\'ephan's leading large-$T$ asymptotics of
	$\log\mathcal A(T)$ as input, we can independently check the
	local-density approximation for the total energy assumed in
	Sec.~\ref{sec:hydro-action}. Indeed, $\log\mathcal A(T)$ is convex by
	its spectral representation. Bounding its derivative by forward and
	backward difference quotients and using the known quadratic asymptotics,
	we obtain
	\[
	 \partial_T\log\mathcal A(T)=\mathcal E+o(J^2T).
	\]
	This confirms the leading value of the integrated energy, although it
	gives no information about its spatial distribution.
	
	Finally, for the probability (rather than the amplitude) we use \eqref{eq:return-prob}. As $I_*(2T)=4I_*(T)$ we find
	\[
	-\log P_{\rm ret}(T)=\log\mathcal A(2T)-2\log\mathcal A(T)
	=-2I_*(T)+o(R^2).
	\]
	This is the result \eqref{eq:tip-rate}. We note that for $\Delta=0$ we have $\mathcal R_{\rm C}=1$ and recover the result following from the exact free-fermion amplitude $\mathcal A(T)=\exp(R^2/2)$.
	\section{Discussion}\label{sec:discussion}

	We have found the hydrodynamic instanton for the return of a domain wall
	in the XXZ spin chain. Unlike the real-time melting
	problem~\cite{BCDF,AntalDW,GobertDW,CDV}, the wall is imposed again at
	the final time. Two features of the solution deserve further discussion.
	The density and current near the melting point have free-fermion profiles
	even in the presence of interactions, and the curvature of the arctic curve
	at this point determines the action of the entire instanton.
	\subsection{Universality of domain-wall melting}\label{sec:universality}

	The emergence of free-fermion profiles \eqref{eq:contact-current} near the
	initial wall is rather surprising. At a generic point of the arctic curve,
	free-fermion behavior is expected on account of the low density of particles
	or holes. Near the initial wall, however, the density varies across the
	entire range from zero to one. In fact, the current is largest precisely
	where the density is one half.

	The origin of free-fermion behavior here is quite different. As the wall
	begins to melt, the width of the liquid in the scaled coordinate $X$ grows as
	$\sqrt{\delta}$, where $\delta=1+Y$. The number of particles transferred
	across the origin grows as $R\sqrt{\delta}$. Since $\dd\delta/\dd\tau=J/R$,
	the current there is of order $J/\sqrt{\delta}$. We argue below that in this
	large-current limit interactions drop out of the leading local fluxes. The
	argument does not rely on integrability and suggests that the same profiles
	persist for a wider class of interactions.
	
	Consider hard-core particles hopping between nearest neighbors with
	amplitude $J/2$. We take a finite-range, translation-invariant interaction
	$\hat V$ diagonal in the occupation basis. For example, one can include the
	term $V_2\sum_n(\hat n_n\hat n_{n+2}-\hat n_n)$. Both frozen energy
	densities are set to zero. With the bias $p$ introduced as in Sec.~\ref{sec:hydro-action}, the generator on a ring is
	\[
	K(p)=\frac J2\left(e^p T_+ + e^{-p} T_-\right)-\hat V,
	\]
	where $T_\pm$ are the right and left hopping operators. Taking $Je^p/2$ as our unit of energy we see that as $p\to+\infty$ the interaction becomes arbitrarily weak and to leading order we are left with hard-core particles moving to the right. A related phenomenon is known in the asymmetric simple exclusion process conditioned on a large current~\cite{PSS}.

	We use the same hydrodynamic description as in Sec.~\ref{sec:hydro-action},
	with $\HH$ the largest real eigenvalue of $K(p)$ per site in the
	thermodynamic limit. We assume $\HH$ differentiable, concave in $\rho$ and
	convex in $p$.
	
	At finite $L$ the interaction changes the diagonal elements of $K(p)$ by at
	most $CL$. After a common shift the matrices are nonnegative, and by
	monotonicity of the Perron eigenvalue the interaction changes the largest
	eigenvalue per site by at most $C$ for any $\rho,p$. Using the result for
	free fermions we obtain
	\begin{equation}
	 \HH(\rho,p)=\frac J\pi\sin(\pi\rho)\cosh p+O(1)
	 =\frac{J}{2\pi}e^p\sin(\pi\rho)+O(1).
	 \label{eq:large-bias}
	\end{equation}

	The concavity in $\rho$ and convexity in $p$ allow us to bound the
	derivatives of $\HH$ by difference quotients, taking $p\to\infty$ before
	letting the increments go to zero. The resulting leading terms are uniform on
	compact subintervals of $0<\rho<1$. Introducing $w=\tfrac12 e^{p+\ii\pi\rho}$
	we have
	\[
	\frac{\HH_\rho}{J}=\operatorname{Re}w+o(e^p),\qquad
	\frac jJ=\frac{\HH_p}{J}=\frac{\operatorname{Im}w}{\pi}+o(e^p).
	\]
	
	Let the arctic curve be parabolic near the wall, $X_b\simeq a_c\sqrt\delta$ where $a_c=\sqrt{2\mathcal R_{\rm C}}$, and assume a smooth scaling solution in this vicinity. With $\eta=X/\sqrt\delta$ we assume
	\[
	\rho(\sqrt\delta\,\eta,-1+\delta)\to f(\eta),\qquad
	\frac{\sqrt\delta\,j(\sqrt\delta\,\eta,-1+\delta)}{J}\to g(\eta)
	\]
	uniformly on compact intervals inside $(-a_c,a_c)$, with $0<f<1$, $g>0$ and $f$ tending to one on the left and zero on the right. At finite $p$ the current is bounded by convexity and the spectral bound on $\HH$. Hence the diverging current requires $p\to+\infty$ and $\sqrt\delta\,w\to F(\eta)=\pi g(\eta)e^{\ii\pi f(\eta)}/\sin(\pi f(\eta))$.
	
	The two hydrodynamic equations can now be combined into a single complex
	equation: $\log w=p+\ii\pi\rho-\log2$, while the corresponding combination
	of the fluxes is $\HH_\rho/J+\ii\pi j/J\simeq w$.
	In coordinates $X=\sqrt\varepsilon\,z$, $\delta=\varepsilon t$ the conserved
	fields are $\rho,p+\tfrac12\log\varepsilon$ with fluxes $\sqrt\varepsilon
	j/J,\sqrt\varepsilon\HH_\rho/J$. Multiplying the first conservation equation
	by $\ii\pi$ and adding the second, we take $\varepsilon\to0$ in integral form
	(against a smooth test function supported inside the liquid). This gives
	$\partial_t\log W+\partial_z W=0$ for $W=t^{-1/2}F(z/\sqrt t)$, or, in the
	original variables, the complex Burgers equation for the leading term in $w$,
	\begin{equation}
	 \partial_\delta w+w\,\partial_X w=0 .
	 \label{eq:contact-burgers}
	\end{equation}

	Now we look for the solution of \eqref{eq:contact-burgers} of the form $w=\delta^{-1/2}F(\eta)$ with $\eta=X/\sqrt\delta$. The equation for $F$ is an ordinary differential equation and can be immediately integrated,
	\[
	(2F-\eta)F'=F,\qquad F^2-\eta F=\mathrm{const}.
	\]
	The quadratic equation bounds $F$ at $\eta=\pm a_c$, where its phase tends to
	$\pi$ and zero, respectively. Hence the constant is real. As
	$\operatorname{Im}F>0$ inside the interval the discriminant vanishes at both
	endpoints. The constant is $-\mathcal R_{\rm C}/2$ and the root with positive
	imaginary part gives
	\begin{equation}
	 w=\frac{X+\ii\sqrt{2\mathcal R_{\rm C}\delta-X^2}}{2\delta}.
	 \label{eq:contact-burgers-solution}
	\end{equation}
	Using $\rho=\arg w/\pi$ and $j/J\simeq\operatorname{Im}w/\pi$ we recover
	\eqref{eq:contact-current}. Also $e^p=2|w|\sim\sqrt{2\mathcal R_{\rm
	C}/\delta}$ consistent with the large $p$ approximation. Only the scale
	$\mathcal R_{\rm C}$ has to be determined from the solution in the whole
	liquid.

	To relate $\mathcal R_{\rm C}$ to the integral of $\HH$, we have to require, as was proved for XXZ in Sec.~\ref{sec:rate}, that the regions near the liquid edges do not give an additional finite contribution to the energy. In the notation above this means ($\rho,p$ evaluated at $X=\sqrt\delta\,\eta$, $Y=-1+\delta$)
	\[
	\lim_{\ell\downarrow0}\limsup_{\delta\downarrow0}
	\int_{|\eta|>a_c-\ell}\sqrt\delta\,
	\frac{|\HH(\rho,p)|}{J}\,\dd\eta=0.
	\]
	Then using $\HH\simeq j$ we find $\mathcal E/(JR)=\mathcal R_{\rm C}/2$ in exactly the same way as in Sec.~\ref{sec:rate}. Under the same assumptions concerning the scaling of the action and its
	relation to the microscopic return amplitude, we obtain
	\[
	 \lim_{T\to\infty}\frac{-\log P_{\rm ret}(T)}{R^2}
	 =\mathcal R_{\rm C}
	\]
	also for this class of models. The explicit dependence of $\mathcal R_{\rm C}$
	on $\gamma$ in \eqref{eq:tip-rate} is, of course, specific to the XXZ chain.

	We used neither integrability nor any particular form of the diagonal
	interaction in deriving these profiles. However, the argument does depend on the kinetic term. If we include the hopping of a particle by two sites, its amplitude is multiplied by $e^{2p}$ and one obtains a different Hamiltonian in the limit of large current.
	
	The emptiness formation problem for the XXZ chain~\cite{JA} illustrates
	how both mechanisms of free-fermion behavior can occur within the same
	instanton. At the observation time, the empty interval is flanked by two
	fully occupied regions. At their outer edges, where they meet the liquid,
	free-fermion behavior emerges because the holes become dilute. At their
	inner edges, the density jumps between zero and one. As these two domain
	walls begin to melt, the large currents lead us to expect the free-fermion
	profiles~\eqref{eq:contact-current}, with the two current pulses flowing
	in opposite directions.
	\subsection{The global solution and open questions}\label{sec:outlook}

	In the calculation of the EFP in Ref.~\cite{JA} we assumed that the map from
	the Bethe-sea coordinates to spacetime was invertible. Here we prove this
	property and also minimality of the action under variations including those
	changing the arctic curve. It would be interesting to derive the
	hydrodynamics used here directly from the microscopic model.

	One could try to extend the tangent method to particles other than the last
	one. If we follow the $n$th particle counted from the right in the limit
	$n/R\to\alpha>0$, its macroscopic trajectory is the contour $u/R=\alpha$
	since the trajectories cannot cross. The spacing and slopes of such contours
	give $|\partial X/\partial\alpha|_Y=1/\rho$ and $\dd X/\dd Y=j/(J\rho)$. This
	would give information about the local density and current in the spirit of
	the tangent method.

	For $\Delta>1$ the melting of two polarized domains may result in an ordered
	region between them. For the antiferroelectric six-vertex model at fixed weights a limit shape with an inner arctic curve enclosing a central facet was announced in Ref.~\cite{Bufetov}. It would be interesting to know whether
	this facet survives the Hamiltonian limit. A region with $\rho=1/2$, $j=0$,
	as in the gapped free-fermion problem~\cite{JGA}, would indicate the facet.
	Staggered spin correlations could establish whether it has N\'eel order.

	Another natural extension is to consider two domain walls separated by a
	distance of order $JT$. As the return time increases, the two liquid regions merge.
	For free fermions this merger gives rise to a third-order phase
	transition~\cite{PGA}. Extending our solution to two domain walls would allow
	us to test the conjecture of Ref.~\cite{PGA} that both the order of the
	transition and the local profiles near the merger, up to rescaling, are
	universal in the presence of interactions.

	The return of a single domain wall illustrates how the cost of a
	macroscopic fluctuation can be determined from the local geometry of its
	limit shape. Since the Euclidean Hamiltonian is conserved, we can evaluate
	it near the melting point, where the hydrodynamics simplifies. Scale
	invariance then relates this conserved quantity to the action of the
	entire instanton. It would be interesting to identify other rare
	fluctuations for which conservation laws and scaling allow us to determine
	the action from the geometry of the limit shape near one or several points.
	\phantomsection
	\section*{Acknowledgements}
	\addcontentsline{toc}{section}{Acknowledgements}

	We thank Boris Khanikati and Dimitri Gangardt for many useful discussions
	and comments on the manuscript. We used ChatGPT (OpenAI, including
	GPT-6.3 Astra) for scientific discussions, assistance with intermediate
	calculations and revision of the manuscript. A.G.A. acknowledges OpenAI
	for providing complimentary access to ChatGPT through the ChatGPT for
	Academic Researchers program.

	\appendix
	
	\section{Evaluation of the boundary response}\label{app:response}
	
	The expression \eqref{eq:response} for the normal derivative of
	a Fourier mode was obtained using dressed sine functions in
	Ref.~\cite[Sec.~7 and App.~B]{JA}. For summing the modes it is
	convenient to introduce the conjugate potential $\psi=\Psi/R$
	as in Ref.~\cite[Secs.~5.6 and~6.1]{JA},
	\[
	 \dd\psi=-s\phi_\chi\,\dd B+s\phi_B\,\dd\chi,\qquad
	 \psi(B,0)=0 .
	\]
	The differential is exact by \eqref{eq:strip-bvp}. The Neumann
	condition on $\phi$ makes $\psi$ constant along $\chi=0$, where
	we fix its additive constant. On the empty edge
	write $\psi_b(v)=\psi(0,\chi_*-v)$. Since $\psi_\chi=s\phi_B$
	and $p_\chi=s\rho_B$, the intercept \eqref{eq:support} is
	$S=\dd\psi_b/\dd p$.

	Only the modes $k_n=2nq$ contribute to the derivative of the potential.
	Integrating $\psi_\chi$ along the edge from $\chi=0$ and using
	\eqref{eq:modes} and \eqref{eq:response} gives the Abel-regularized trace
	\[
	\psi_{b,\varepsilon}(v)=hq\sum_{n\ge1}e^{-\varepsilon k_n}
	\left[1+\int_{\mathbb R}\K(z)e^{-k_n|z|}\,\dd z\right]\sin(k_nv).
	\]
	Summing the geometric series and taking $\varepsilon\downarrow0$ on the open edge gives
	\begin{equation}
		\psi_b(v)=\frac{hq}2\cot(q v)+\frac{hq}2\int_{\mathbb R}
		\K(z)\frac{\sin(2q v)}{\cosh(2q z)-\cos(2q v)}\,\dd z .
		\label{eq:poisson}
	\end{equation}
	At the middle slice $v=\gamma/2$, and $\psi_b(\gamma/2)=0$.

	Write $R_L(v,\omega)=\sinh[(L/2-v)\omega]/\sinh(L\omega/2)$.
	The Fourier transform of $\K$ is $\widehat{\K}(\omega)=R_\pi(\gamma,\omega)$.

	Both transforms in \eqref{eq:poisson} follow from the identity, for $0<a<2\pi$,
	\[
	\int_{\mathbb R}e^{i\xi z}\frac{\sin a}{\cosh z-\cos a}\,\dd z
	=2\pi\frac{\sinh[(\pi-a)\xi]}{\sinh(\pi\xi)} .
	\]
	For $\xi>0$ and $a\ne\pi$, shift the contour up by $2\pi i$.
	The poles at $ia$ and $i(2\pi-a)$ contribute opposite residues before
	multiplication by the Fourier factor. The shift multiplies the integral
	by $e^{-2\pi\xi}$. Evenness and continuity cover the remaining cases.
	Scaling $z$ by $2q$ for the Poisson quotient and by $2$ for $\K$ gives,
	by Parseval, the scattering term
	$\frac h2\int_0^\infty\widehat{\K} R_\gamma(v,\omega)\,\dd\omega$ in
	\eqref{eq:poisson}. In $(\widehat{\K}-1)R_\gamma$ the difference of the
	hyperbolic sines cancels $\sinh(\gamma\omega/2)$, leaving
	$R_\pi(\gamma-v,\omega)-R_\pi(v,\omega)$. Expand each $R_L$ in
	$e^{-L\omega}$ and pair terms to obtain
	\[
	\int_0^\infty R_L(v,\omega)\,\dd\omega
	=\sum_{a=0}^\infty\left(\frac1{v+aL}-\frac1{L-v+aL}\right)
	=\frac{\pi}{L}\cot\frac{\pi v}{L},\qquad 0<v<L.
	\]
	Adding the bare cotangent in \eqref{eq:poisson} gives
	\begin{equation}
	 \psi_b(v)=h\left[q\cot(q v)+\frac{\cot(\gamma-v)-\cot v}{2}\right].
	 \label{eq:psi-edge}
	\end{equation}
	Applying $\dd/\dd p=-[\sin v\sin(\gamma-v)/h]\,\dd/\dd v$
	yields \eqref{eq:edgeS}.

	To find the curvature at the initial wall, put $z=e^{-p}$, so
	$v=\arg(1+ze^{i\gamma})$ and $m=(1-z^2)/(2z)$. To take the derivative
	in \eqref{eq:envelope}, first combine the growing terms in \eqref{eq:edgeS},
	\[
	S(m)-m=\frac1z\left[\left(\frac{q\sin v}{\sin(q v)}\right)^2-1\right]
	=A_0z+O(z^2),\qquad A_0=\frac{(q^2-1)\sin^2\gamma}{3}.
	\]
	After removal of the singularity, $S(m)-m$ is real analytic in $z$ at zero.
	Differentiating its convergent series in \eqref{eq:envelope} gives
	$Y=-1+2A_0z^2+O(z^3)$ and $X=2A_0z+O(z^2)$. In particular
	$X^2/(1+Y)\to2A_0$.
	
	To see that the middle-slice edge is nondegenerate, put $z=\gamma^2/4$,
	$z_*=\pi^2/4$. The functions $F(z)=z_*\sin^2\sqrt z/z$ and
	$L_0(z)=z\cot^2\sqrt z$ are convex on $0<z<z_*$. For the former use
	$F/z_*=\int_0^2(1-t/2)\cos(t\sqrt z)\,\dd t$ (the integrand is convex
	for $t\sqrt z<\pi$); for the latter use the power series of $\csc^2$,
	whose coefficients beyond the pole are positive. The tangent to $F$ at $z_*$
	and the chord of $L_0$ give $X_0=F-1\ge1-z/z_*\ge L_0>0$.
	Thus \eqref{eq:mid-edge} gives $S''(0)=z_* X_0/(2L_0)-1\ge\pi^2/8-1>0$.

	For completeness, the two mean densities compared in Sec.~\ref{sec:density} agree only at the free-fermion point. Using $X_0=q^2\sin^2(\gamma/2)-1$, we see that $h/(2\gamma X_0)=1/\pi$ is equivalent to
	\[
	G(\gamma)=\pi^2\sin^2(\gamma/2)-\gamma^2-\frac{\pi\gamma}{2}\sin\gamma=0.
	\]
	Now $G(0)=G'(0)=G(\pi/2)=G(\pi)=0$, and $G^{(3)}(\gamma)=(\pi/2)[(3-\pi)\sin\gamma+\gamma\cos\gamma]$ has exactly one zero in $(0,\pi)$, since $\gamma\cot\gamma$ decreases from one to minus infinity. An additional zero of $G$ in this interval would give at least two zeros of $G^{(3)}$ by Rolle's theorem. Thus $\gamma=\pi/2$ is the only solution.
	
	\paragraph{Comparison with the tangent method.}
	In the six-vertex tangent method the path that leaves the liquid continues
	along a straight segment~\cite{CS}. St\'ephan determines its slope and its
	exit position from a boundary excitation~\cite[Eqs.~(112)--(120)]{S22}.
	With his angle $\alpha=\pi-\gamma$, put $f=h/[\sin v\sin(\alpha+v)]$ and
	$g=\cot(\alpha+v)-q\cot(q v)$. The slope in our units is $-hf'/(2f)$ and
	the exit is at $Y=1$, $X_2=hg'/f$, where primes denote $v$ derivatives.
	
	Equation~\eqref{eq:edgep} gives $f=-p'(v)$ and $-hf'/(2f)=\sinh p=m$.
	The tangent thus intersects the middle slice at $X_2-m$.
	On the strip, \eqref{eq:psi-edge} gives $\psi_b=-h(g+f/2)$, hence
	\[
	S(m)=\frac{\dd\psi_b}{\dd p}=\frac{hg'}{f}-m=X_2-m .
	\]
	The drift of a single spin fixes the slope independently of the source
	strength. Agreement of the intercepts at every finite tilt tests both
	the source strength and the dressed response \eqref{eq:response}.

	\section{The middle-slice energy and Green's identity}\label{app:green}

	We calculate the middle-slice energy ($p=0$) as a flux along the sides of
	the Bethe half-strip and deform the contour to a small semicircle about
	C.

	On the right half of the middle slice, $\chi=0$ and the Bethe
	rapidities are real. Writing $\mathcal P(B)=-e(\rho(B,0))$ for the
	negative of the energy per site, we have
	\[
	 \rho(B,0)=\langle 1,\D_Ba_1\rangle,\qquad
	 \mathcal P(B)=\pi Jh\langle a_1,\D_Ba_1\rangle ,
	\]
	where $\langle a,b\rangle=\int_{-B}^B a(z)b(z)\,\dd z$.
	Endpoint differentiation~\cite[App.~A]{JA} gives
	$\mathcal P'=2\pi Jh\,\varrho(B)^2$ and $\rho_B=2Z\varrho(B)$, hence
	$2\mathcal P'/\rho_B^2=Jh s$. Along $\chi=0$ the position
	$x=R\phi_B/\rho_B$ decreases from $RX_0$ to zero as $B$ runs
	from zero to infinity. By reflection and integration by parts,
	\begin{equation}
	 \mathcal E=2\int_0^\infty x\mathcal P'\,\dd B
	 =JRh\int_0^\infty s\,\phi_B(B,0)\rho_B(B,0)\,\dd B .
	 \label{eq:Mint}
	\end{equation}
	The endpoint terms vanish since $\mathcal P(0)=0$, $x(\infty)=0$
	and $\mathcal P(\infty)$ is finite.

	Both $j/J=(h/2)\rho_\chi$ and $U=\phi-j/J$ solve the strip
	equation. Excise a semicircle of radius $\varepsilon$ about the
	contact. Green's identity on the remaining domain gives, with
	$n$ the outward normal,
	\[
	 \oint s\left[U\,\partial_n(j/J)-(j/J)\,\partial_n U\right]\dd l=0 .
	\]
	On $\chi=0$ we have $j=0$, $U=\phi$ and $\partial_n=-\partial_\chi$.
	Since $(s\rho_B)_B=-s\rho_{\chi\chi}$, the contribution from this side is
	\[
	 -\frac h2\int_0^\infty s\phi\,\rho_{\chi\chi}\,\dd B
	 =-\frac h2\int_0^\infty s\phi_B\rho_B\,\dd B
	 =-\frac{\mathcal E}{2JR}.
	\]
	Here $\phi(0,0)=0$ and $\nabla\rho$ decays at infinity. At
	$\chi=\gamma$ both $\rho_{\chi\chi}$ and the normal change sign,
	giving the same flux. The contribution at infinity vanishes, and
	both fields vanish on the straight parts of $B=0$.

	On the semicircle $\partial_n=-\partial_r$. In the polar coordinates
	of Sec.~\ref{sec:contact-profiles},
	\[
	 U=\lambda r\sin\theta+o(r),\qquad
	 \frac jJ=\frac{h\sin\theta}{2\pi r}+o(r^{-1}),\qquad
	 \lambda=\partial_B U(0,\chi_*).
	\]
	The expansions hold uniformly after applying $r\partial_r$ as well,
	by the rescaling estimates of Appendix~\ref{app:invertibility}.
	The two terms in the flux contribute equally as $\varepsilon\to0$.
	With $s(0)=\pi$ and $\dd l=r\,\dd\theta$, the balance gives
	\begin{equation}
	 \frac{\mathcal E}{JR}
	 =h\lambda\int_0^\pi\sin^2\theta\,\dd\theta
	 =\frac{\pi h\lambda}{2}=\frac{\mathcal R_{\rm C}}2 .
	 \label{eq:green}
	\end{equation}

	\section{Numerical evaluation and checks}\label{app:numerics}

	\paragraph{Reconstruction of the density.}
	For Fig.~\ref{fig:density} we evaluated \eqref{eq:liquid-fields} at
	$\Delta=\pm1/2$. We used 128 Gauss--Legendre nodes in
	\eqref{eq:dressing} and tabulated $s(B)$ up to $B_{\max}=4\gamma$.
	We solved the radial equation of Sec.~\ref{sec:strip-modes} backwards
	from $T_k'(B_{\max})=-kT_k(B_{\max})$ and normalized each mode by
	$T_k(0)=1$. To avoid large exponentials we evolved the logarithmic
	derivative of $e^{kB}T_k(B)/Z(B)$.

	Near $B=0$ the Fourier series \eqref{eq:modes} converge slowly,
	especially after differentiation. We therefore separated the leading
	large-$k$ term by writing $T_k(B)=Z(B)e^{-kB}+\delta T_k(B)$.
	Put $q=\pi/\gamma$, $h=\sin\gamma$ and $z=\exp[-qB+iq(\chi-\gamma/2)]$.
	Substituting $Z(B)e^{-kB}$ for $T_k$ in \eqref{eq:modes} gives the
	Taylor series of $\operatorname{artanh}z$ for the odd harmonics and
	a geometric series for the even ones. Including the constant terms,
	we obtain
	\begin{equation}
	 \rho_{\rm lead}=\tfrac12+\frac{2Z(B)}{\pi}
	 \operatorname{Im}(\operatorname{artanh} z),\qquad
	 \phi_{\rm lead}=\frac{h}{2\gamma}+\frac{hZ(B)}{\gamma}
	 \operatorname{Re}\frac{z^2}{1-z^2}.
	 \label{eq:leading-sums}
	\end{equation}
	We added the remaining sums in \eqref{eq:modes} with $T_k$ replaced
	by $\delta T_k$, retaining 1024 terms in each. To evaluate
	\eqref{eq:inverse} we differentiated \eqref{eq:leading-sums}
	analytically, including the $B$ dependence of $Z$, and the remaining
	sums term by term.

	We mapped a $169\times141$ mesh to the lower right quarter of the
	liquid. In $B/\gamma$ we used 14 logarithmically spaced intervals
	from $0.003$ to $0.006$ and 154 from $0.006$ to $3$. In $\chi/\gamma$
	we used 140 equal intervals from $0$ to $1/2$. We interpolated within
	the mapped triangles and obtained the other quarters by reflection.

	As a numerical consistency check within the hydrodynamic theory,
	we evaluated the Bethe integrals directly. We used 144
	Gauss--Legendre nodes on the real interval for dressing and 144 per
	segment of the deformed contour for the source integrals.
	On two test grids spanning
	$0.003\le B/\gamma\le2.5$, the absolute differences at fixed $(B,\chi)$
	were at most $1.2\times10^{-10}$ in each coordinate, $X$ and $Y$,
	and $5\times10^{-11}$ in $\rho$. These bounds apply before interpolation.

	\paragraph{Particle transfer in a finite chain.}
	To test \eqref{eq:transfer} on a 64-site open chain, we computed
	the mean number of particles on the right at $\tau=0$, i.e.,
	the expectation of $\hat N_0$ in the normalized state $\ket{\psi_T}$
	of \eqref{eq:microenergy}. We evolved the wall
	for imaginary time $T/2$ using a matrix product state with fixed
	particle number. Each time step ($J\delta\tau=0.025$) consisted
	of forward and backward sweeps of two-site gates, each acting for
	half a step. We kept at most 224 singular values per bond and discarded
	those below $10^{-15}$ times the largest.

	\begin{center}
		\begin{tabular}{@{}rccccc@{}}
			\toprule
			& \multicolumn{4}{c}{$\langle \hat N_0\rangle_{T,0}/R$}
			& Hydrodynamics\\
			\cmidrule(lr){2-5}
			$\Delta$ & $R=4$ & $R=6$ & $R=8$ & $R=10$ & $\sin\gamma/(2\gamma)$\\
			\midrule
			$ 1/2$ & 0.4173 & 0.4118 & 0.4107 & 0.4120 & 0.4135\\
			$ 0$   & 0.3111 & 0.3186 & 0.3179 & 0.3172 & 0.3183\\
			$-1/2$ & 0.2083 & 0.2055 & 0.2069 & 0.2065 & 0.2067\\
			\bottomrule
		\end{tabular}
	\end{center}

	At $\Delta=0$ the unrounded ratios agree with the infinite-chain
	result $R^{-1}\sum_{k\ge1}kJ_k(R)^2$ (Appendix~\ref{app:free})
	to within $2.2\times10^{-6}$. At $\Delta=1/2$, the ratios changed by
	less than $3\times10^{-5}$ when we increased the bond dimension to 320
	and lowered the relative cutoff to $10^{-16}$.

	At $R=10$ all three ratios lie within $0.0016$ of the hydrodynamic
	prediction. The deviations vary nonmonotonically with $R$, so we make
	no extrapolation.

	Particle transfer tests only the zero mode of the strip equation.
	A more stringent test would compare the full density and current
	profiles at fixed nonzero $Y$ with microscopic calculations.
	With the same matrix product state method, one could evolve the wall
	from the two ends of the slab for unequal imaginary times $T/2\pm\tau$
	and evaluate the matrix elements in Eqs.~\eqref{eq:bridge}
	and~\eqref{eq:micro-current}. We leave this comparison for future work.

	\section{Free-fermion solution and action}\label{app:free}
	
	For free fermions put $r=\pi\rho$, the half-width of the occupied momentum interval.
	The staggered generator has dispersion $J\cos k$. The hop bias translates
	both endpoints by $ip$ while leaving their separation $2r$ fixed. Integrating
	$J\cos(k+ip)$ over $[-r,r]$ with measure
	$\dd k/(2\pi)$ gives $\HH=J\sin r\cosh p/\pi$. Hence $s=\pi$ and \eqref{eq:hodograph}
	is Laplace's equation on $0<r<\pi$, $p>0$. The dimensionless
	potential $\phi=\sin r\cosh p/\pi$ is harmonic. To identify it with
	the strip solution, note that $r,p$ are harmonic conjugates and
	$j/J=\sin r\sinh p/\pi=\rho_\chi/2$. Thus
	$\phi-j/J=\sin r\,e^{-p}/\pi$ is bounded and vanishes at $B=0$
	away from the contact. The trace of $\phi$ is therefore
	$\tfrac12\delta(\chi-\chi_*)$, in agreement with
	\eqref{eq:strip-bvp} at $h=1$. The potential also satisfies the
	Neumann conditions and is bounded at infinity. Uniqueness of the
	separated solution identifies $\Phi=R\phi$, and \eqref{eq:plane}
	then gives \eqref{eq:freemap}.

	For the infinite free chain the occupation at $x=n-\tfrac12$ is the tail
	$\sum_{k\ge n}J_k(R_Y)^2$ of the discrete Bessel kernel, with
	$R_Y=R\sqrt{1-Y^2}$~\cite[Apps.~A.1 and A.3]{Allegra} (see also
	Ref.~\cite{BOO} for the discrete Bessel kernel in the Plancherel setting).
	The characteristic function of the rescaled weights is
	$\sum_k J_k(R_Y)^2 e^{itk/R_Y}=J_0(2R_Y\sin[t/(2R_Y)])$, which tends to $J_0(t)$ as
	$R_Y\to\infty$. The limiting measure is the arcsine law on $[-1,1]$, giving
	\eqref{eq:freeprofile} throughout the disk.

	We can also integrate the free-fermion action over the entire disk.
	On a chord of half-width $R_Y$,
	$p=-\operatorname{artanh}Y$ and $\int\sin(\pi\rho)\,\dd x=\pi R_Y/2$.
	The two terms contribute $\int\HH\,\dd x=JR/2$ and
	$\int pj\,\dd x=(JR/2)Y\operatorname{artanh}Y$, giving
	\[
	I_{\rm XX}=\frac{R^2}{2}\int_{-1}^1\big[Y\operatorname{artanh}Y-1\big]\,\dd Y
	=-\frac{R^2}{2}.
	\]
	The integral converges even at the tips (a cap of thickness $\delta$ contributes
	$O(R^2\delta[1+|\log\delta|])$). The result agrees with \eqref{eq:rate} and the exact
	free-chain amplitude $\mathcal A(T)=\exp(R^2/2)$~\cite{S17,S22}.
	
	\section{Invertibility of the transformations}\label{app:invertibility}

	We prove that the Bethe half-strip maps bijectively onto the state
	space $0<\rho<1$, $p>0$ and also onto the lower half of the liquid
	in the $(X,Y)$ plane. The argument gives $S''(m)>0$ at every finite
	slope, as required in Sec.~\ref{sec:edge-law}.

	\subsection{Invertibility of the single-sea parametrization}

	At fixed $B$ the density increases strictly with $\chi$. Indeed,
	$w=\rho_\chi$ is the Dirichlet Poisson kernel with unit source at
	$\chi_*$, by differentiation of \eqref{eq:modes}. Applying the maximum
	principle first to smooth monotone approximations of the step gives
	$0<\rho<1$ and $w>0$ in the open strip. Thus $G=\rho_B+iw\ne0$.
	By \eqref{eq:stream},
	\begin{equation}
	 \det\frac{\partial(\rho,p)}{\partial(B,\chi)}=s|G|^2>0,\qquad
	 \left.\frac{\dd p}{\dd B}\right|_\rho=-s\frac{|G|^2}{w}<0 .
	 \label{eq:inv-state}
	\end{equation}
	It remains to follow a density level from the wall to zero bias.
	We give the estimates at its ends in a form that will also determine
	the boundary values of the spacetime map.

	\paragraph{The center.}
	At large $B$ the lowest nonconstant mode dominates. To control the
	remainder, note that $\|\K\|_1=|1-2\gamma/\pi|<1$. For $\K\le0$ the
	Neumann series bounds $Z$ between $1$ and $(1-\|\K\|_1)^{-1}$.
	For $\K\ge0$ the iteration $f\mapsto1-\K_B f$ preserves the interval
	$[1-\|\K\|_1,1]$. Thus $s=\pi/Z^2$ is bounded above and away from zero.
	Rescaling the integral equation to $[-1,1]$ also shows that $s$ is
	analytic at every finite $B\ge0$.

	The decaying mode $T_k$ of Sec.~\ref{sec:strip-modes}
	uniquely minimizes $\int_0^\infty s[(T_k')^2+k^2T_k^2]\,\dd B$
	at fixed boundary value. Put $\eta=s_{\min}/s_{\max}$ and
	$d_k=-T_k'/T_k$. The positive decaying mode normalized to one at $B$
	has minimum energy $s(B)d_k(B)$ on $[B,\infty)$ in this
	variational problem.
	Comparison with the unweighted minimum $k$ gives
	$\eta k\le d_k\le k/\eta$. Subtracting the Riccati equations for $d_l$
	and $d_k$ and integrating from infinity gives, for $l>k$,
	\begin{equation}
	 d_l-d_k=(l^2-k^2)\int_B^\infty\frac{s(t)}{s(B)}
	   e^{-\int_B^t(d_l+d_k)\,\dd u}\,\dd t\ge \eta^2(l-k).
	\end{equation}
	Hence $T_l/T_k\le e^{-\eta^2(l-k)B}$, and \eqref{eq:modes} yields
	\[
	 G=\frac{2T_q}{\pi}\left[d_q\cos(q\chi)+iq\sin(q\chi)+o(1)\right]
	\]
	uniformly, also after one angular derivative. In particular $\rho\to1/2$
	and $p\to0$, since $p(B,0)=0$ and $p_\chi=s\rho_B$.

	\paragraph{The initial wall.}
	Write $t=\chi-\chi_*$ and $r^2=B^2+t^2$. Rescaling
	$(B,t)=\varepsilon(b,y)$ gives a constant-coefficient equation in the
	limit. The unique bounded harmonic extension of the step is
	$\tfrac12+\pi^{-1}\arctan(y/b)$. Uniqueness follows by odd reflection
	of the difference and removability of the origin. Elliptic compactness
	therefore gives convergence to this profile. Interior and flat-boundary
	estimates give convergence with all derivatives on closed half-annuli
	away from the origin, since the boundary data are locally constant there.
	In particular, uniformly in angle,
	\[
	 \varepsilon G\longrightarrow \frac{i}{\pi(b-iy)},\qquad
	 \nabla p=-\frac{(B,t)}{r^2}+o(r^{-1})
	\]
	by \eqref{eq:stream}. The angular variation of $p$ is $o(1)$, so its
	empty-edge value \eqref{eq:edgep} gives $p=\log(h/r)+o(1)$ throughout
	the semicircle.

	\paragraph{Density levels.}
	On $\chi=0$ the Hopf lemma gives $w_\chi>0$. Since
	$(s\rho_B)_B=-s w_\chi$ and $s\rho_B\to0$ at infinity,
	$\rho_B(B,0)>0$ for every finite $B>0$. Thus $\rho(B,0)$ increases
	from zero to $1/2$.
	For any $0<\rho_*<1/2$ the level $\rho=\rho_*$ is a single graph
	$\chi(B)$ from the contact to the unique point on $\chi=0$ with that
	density. Along it $p$ decreases from infinity to zero by
	\eqref{eq:inv-state}. Reflection gives the levels above half filling.
	At half filling the level is $\chi=\chi_*$ and extends to $B=\infty$.
	This proves the one-to-one correspondence between the single-sea coordinates
	and the local states.

	\subsection{The characteristic velocity and the boundary of the liquid}

	The reconstruction \eqref{eq:liquid-fields} requires
	$\beta=\operatorname{Im}V>0$. We first reduce this sign question to
	the boundary, where we can also read off the image of the strip.
	For any solution $f$ of the strip equation, write $G[f]=f_B+if_\chi$,
	$D=\partial_B-i\partial_\chi$ and $a_s=s'/s$. Then
	\begin{equation}
	 DG[f]=-\tfrac12 a_s(G[f]+\overline{G[f]}),\qquad
	 D\left(\frac{G[f]}{G}\right)=ia_s\frac{\overline G}{G}
	   \operatorname{Im}\frac{G[f]}{G}.
	 \label{eq:inv-ratio}
	\end{equation}
	This applies to $V=hG[w]/(2G)$ and $W=G[\phi]/G$.
	Writing $G=|G|e^{i\omega}$ and eliminating the real part of $V$ gives
	\begin{equation}
	 \nabla\cdot(\nabla\beta-\mathbf d\beta)=0,\qquad
	 \mathbf d=a_s(\cos2\omega,\sin2\omega).
	 \label{eq:inv-adjoint}
	\end{equation}
	On a smooth bounded domain nonnegative boundary values imply $\beta\ge0$.
	Solve $(\nabla^2+\mathbf d\cdot\nabla)\zeta=-f$ with $f\ge0$ and zero
	boundary data. The maximum principle gives $\partial_n\zeta\le0$, hence
	$\int\beta f=-\int_{\partial}\beta\,\partial_n\zeta\ge0$ by Green's identity.

	\paragraph{The middle slice.}
	On $\chi=0$ both $w_\chi$ and $\rho_B$ are positive, so
	$\beta=hw_\chi/(2\rho_B)>0$. Reflection gives the same sign on
	$\chi=\gamma$. On both sides $W$ is real and $Y=0$.
	At the infinite end the lowest modes give
	\begin{equation}
	 \beta=\frac h2\frac{d_q q^2}{d_q^2\cos^2(q\chi)+q^2\sin^2(q\chi)}
	  +o(1),\qquad W=O(T_{2q}/T_q).
	\end{equation}
	Thus $V$ stays bounded, $\beta$ is bounded away from zero and
	$(X,Y)\to(0,0)$ uniformly.

	\paragraph{The frozen edges.}
	On the empty edge $B=0$, $\chi<\chi_*$, put $C=\rho_B(0,\chi)>0$
	and $A=\phi_B(0,\chi)$. The strip equation gives $f_{BB}=-a_s f_B$
	there for $f=\rho,\phi,w$. Expanding the ratios gives
	\begin{equation}
	 V=m+iB m_\chi+O(B^2),\qquad
	 W=S(m)+iB S'(m)m_\chi+O(B^2),
	 \label{eq:inv-edge}
	\end{equation}
	where $S=A/C$ and $m=h C'/(2C)=\sinh p$. By \eqref{eq:edgep},
	$m_\chi=\pi C\cosh p>0$, so that $\beta>0$ just inside the edge.
	Substituting \eqref{eq:inv-edge} into the complex hodograph equation
	\eqref{eq:inverse} we obtain
	\[
	 X-mY-S(m)-\ii B m_\chi\big[Y+S'(m)\big]+O(B^2)=0.
	\]
	In the limit $B\to0$ the real part gives the tangent equation
	\eqref{eq:support}, while the imaginary part, after division by
	$B m_\chi$, gives the envelope condition $Y=-S'(m)$. Together they
	reproduce \eqref{eq:envelope}. Reflection gives the full edge.
	Even reflection of $\rho,\phi$ covers the regular corners.

	\paragraph{The contact.}
	Rescaling gives $\varepsilon V\to ih/[2(b-iy)]$ in $C^1$ on half-annuli. Hence
	\begin{equation}
	 |G|\asymp r^{-1},\qquad |\nabla(1/G)|=O(1),\qquad
	 \beta=\frac{hB}{2r^2}[1+o(1)] .
	 \label{eq:inv-contact}
	\end{equation}
	Uniformity as $B/r\to0$ follows by integrating the error in the
	normal derivative from $b=0$, where both imaginary parts vanish.

	The singular terms cancel in $U=\phi-j/J=h\widetilde P$ by
	\eqref{eq:shifted-poisson}. The shifted kernel is smooth up to $B=0$
	near the contact. To see this, approximate its displaced source by
	smooth positive unit pulses. The solutions have bounded local $L^1$
	norms by preservation of the mean and zero trace near the contact.
	Odd reflection in $B$ with the even Lipschitz extension of $s$ gives
	local boundedness, and one-sided elliptic estimates then bound all
	derivatives. Consequently $W-V=G[U]/G=O(r)$ has bounded gradient.
	It is real on $B=0$, so its imaginary part is $O(B)$. We obtain
	\[
	 Y+1=-\frac{\operatorname{Im}(W-V)}{\beta}=O(r^2),\qquad
	 X=\operatorname{Re}(W-V)+(Y+1)\operatorname{Re}V=O(r).
	\]
	This verifies the uniform limit $(X,Y)\to(0,-1)$ used to fix the source.

	Exhaust the strip by long rectangles with the contact excised and
	the left side slightly displaced into the interior. The estimates
	above allow smooth boundaries with $\beta>0$. Adjoint positivity
	and the Harnack inequality give $\beta>0$ throughout the strip.

	\subsection{Coverage of the liquid and curvature of its boundary}

	We use the winding number of the boundary image about $(X_*,Y_*)$
	to count the preimages of that point. Put $F=\phi+Y_*j/J$ as in
	Sec.~\ref{sec:edge-law}. By \eqref{eq:inverse},
	\begin{equation}
	 \F\equiv\frac{G[F-X_*\rho]}{G}=W+Y_* V-X_*=(X-X_*)-V(Y-Y_*).
	 \label{eq:inv-test}
	\end{equation}
	Since $\beta>0$, the zeros of $\F$ in the strip are precisely the preimages.

	\paragraph{Each preimage counts positively.}
	By \eqref{eq:inv-ratio}, $D\F=ia_s(\overline G/G)\operatorname{Im}\F$.
	Thus at a zero the first nonvanishing homogeneous Taylor term is
	annihilated by $D$. In the interior the fields are real analytic
	by elliptic regularity~\cite{GT,MN}, and $\F$ cannot vanish identically
	since the center and the contact have different time coordinates.
	At a zero $(B_0,\chi_0)$ we therefore have
	\[
	 \F=C_n\big[\chi-\chi_0+i(B-B_0)\big]^n+O\big(
	   |(B-B_0,\chi-\chi_0)|^{n+1}\big),\qquad C_n\ne0,\quad n\ge1 .
	\]
	As $(B,\chi)$ goes around the zero counterclockwise, $\F$ winds
	clockwise $n$ times. The real linear map
	$(\delta X,\delta Y)\mapsto\delta X-V(B_0,\chi_0)\delta Y$
	also reverses orientation, since its determinant is $-\beta$.
	Thus the local degree of $(X,Y)$ is $n$, with $n>1$ at a critical
	point. In particular the map is open.

	The coordinate $e^{-q(B+i\chi)}$ compactifies the strip to a half-disk.
	The boundary limits proved above give a continuous extension.
	For a point off the boundary image the winding number of that image
	is the sum of the local degrees~\cite{degree}. It must therefore
	be nonnegative.

	\paragraph{The envelope has no folds.}
	To show that $S'$ increases from zero to one, write \eqref{eq:edgeS} as
	\[
	 S-m=\sin v\sin(\gamma-v)
	    \left[q^2\csc^2(qv)-\csc^2v\right].
	\]
	The bracket is positive and increasing for $0<v\le\gamma/2$,
	as seen by expanding $\csc^2$ at zero and canceling the double pole.
	The prefactor also increases, while $m$ decreases. Thus $S>m$,
	$S'<1$, and $S'(0)=0$, $S'(\infty)=1$ by symmetry and
	Appendix~\ref{app:response}.

	Take a horizontal line $Y=-y$ with $y<1$, $y\ne0$, and assume
	that $y$ is a regular value of $S'$, i.e., $S''(m)\ne0$ whenever
	$S'(m)=y$. The line intersects the right edge at the extrema of
	$S(m)-my$, where $X=S(m)-my>0$. There are only
	finitely many by analyticity and the endpoint limits. In positive
	boundary orientation $m$ decreases, so minima give upward crossings
	and maxima give downward crossings.

	For $0<y<1$ the extrema alternate, starting and ending with minima.
	For $y<0$, if there are extrema, they start with a maximum and end
	with a minimum. In either case, if a maximum occurs, every minimum
	has a larger neighboring maximum. A ray directed to the right from
	a point between the largest minimum and the largest maximum would
	then meet only downward crossings, giving negative winding. This
	is impossible. Hence $S'$ takes no negative values and attains
	each regular value in $(0,1)$ just once. Analyticity implies strict
	monotonicity.

	The boundary now winds once around each point of the lower liquid
	and zero times outside it. Any backtracking on $Y=0$ cancels.
	Each interior point therefore has a single preimage of degree one,
	and exterior points have none. Openness excludes interior preimages
	of the boundary. This proves global invertibility with positive
	Jacobian. On $\chi=0$, even reflection of $\rho,\phi$ extends the
	map across the side. At each point there the same expansion for $\F$
	has $n=1$, since $\operatorname{Im}\F=-\beta Y>0$ just inside the
	strip. Since $\F=X-X_*$ on the side, $X_B$ never vanishes there. Thus $X$
	decreases from $S(0)$ to zero.

	\paragraph{Strict positivity of $S''$.}
	Strict monotonicity of $S'$ still allows isolated zeros of $S''$.
	To exclude them, fix a point $(X_b,Y_b)$ on the empty edge with
	finite slope $m_b>0$. Use this point as the target in
	\eqref{eq:inv-test}. On $B=0$ near the corresponding $\chi_b$,
	\[
	 \F=S(m)-S(m_b)-S'(m_b)(m-m_b)\ge0 .
	\]
	If $S''(m_b)=0$, this analytic function has a zero of even order
	$n\ge4$ in $\chi-\chi_b$, since $m_\chi>0$. The coefficients of the
	equation for $\F$ are smooth up to this edge and $G\ne0$ there.
	The equation determines the normal derivatives successively from
	the trace, so the leading term is again
	$C_n(\chi-\chi_b+iB)^n$, now with $C_n>0$.

	On a small semicircle $\chi-\chi_b+iB=\varepsilon e^{i\vartheta}$,
	this would make $\F$ cross the positive real axis near
	$\vartheta=2\pi/n$, strictly inside the strip. But a positive real
	$\F$ requires $Y=Y_b$ and $X>X_b$ by \eqref{eq:inv-test}. Such a
	point lies outside the liquid. This contradiction proves
	$S''(m)>0$ for $0<m<\infty$. Appendix~\ref{app:response} covers $m=0$.

	\section{Variational minimality and duration variation}\label{app:duration}

	Stationarity inside the liquid does not establish minimality against
	variations that move the arctic curve. We extend the conservation law
	$p_\tau+\mu_x=0$ through the frozen regions. In the liquid $p=L_j$,
	$\mu=\HH_\rho=-L_\rho$. On a facet $j=0$ for every bias, so $p$ can match
	the liquid at the edge. Variations can only add particles on the empty
	side or holes on the full side, leaving freedom in the supporting slope
	$-\mu$ at fixed $p$. We use it to satisfy the conservation law globally.

	\paragraph{Admissible heights.}
	We use the Hamiltonian of Sec.~\ref{sec:bethe}, even in $p$ and
	invariant under $\rho\mapsto1-\rho$, with
	\[
	 \HH(0,p)=\HH(1,p)=0,\qquad
	 \HH(\rho,p)=J(\cosh p+\Delta)\rho+o(\rho)\quad(\rho\downarrow0).
	\]
	Take $L(\rho,j)=\sup_p(pj-\HH)$, extended by $+\infty$ outside
	$0\le\rho\le1$. At either frozen filling $L$ is zero for $j=0$
	and infinite otherwise. We compare heights in $W^{1,1}$ on bounded
	spatial intervals over the slab, with finite Lebesgue action,
	the time traces \eqref{eq:height}, $0\le-u_x\le1$, and $u\to0$ as
	$x\to+\infty$, $u+x\to0$ as $x\to-\infty$.

	For the proposed minimizer $u_*$, \eqref{eq:inverse} gives
	$\dd\phi=X\dd\rho-Y\dd(j/J)$, hence
	\begin{equation}
	 u_*/R=\phi-\rho X+Yj/J,\qquad
	 \dd(u_*/R)=-\rho\,\dd X+(j/J)\,\dd Y .
	 \label{eq:height-reconstructed}
	\end{equation}
	At the frozen edges $\phi=j=0$ and $\rho=0,1$, so the height and
	its slopes match the planes. Near the initial wall the estimates
	of Appendix~\ref{app:invertibility} give
	$u_*/R=U+(Y+1)j/J-\rho X=O(r)$, as required at the contact.
	At the center $\rho\to1/2$ and $j,p\to0$. Time reflection supplies
	the upper half.

	\paragraph{Convexity in the liquid.}
	By $JV=a+i s b$ in Sec.~\ref{sec:parametric}, $\operatorname{Im}V=sb/J$.
	Appendix~\ref{app:invertibility} and time reflection therefore give
	$b>0$ and $c=-s^2b<0$ in the regular liquid. The bounds on $s,V$
	also bound the Hessian of $\HH$ on bounded bias intervals, including
	the approach to the central state. Integrating along paths avoiding
	that state shows that the first derivatives extend continuously
	there and to the finite-bias edges. In particular
	$\mu(0,p)=-\mu(1,p)=J(\cosh p+\Delta)$.

	At each fixed $0<\rho<1$ the current increases from $-\infty$ to
	$+\infty$ with $p$, by $b>0$, reflection and the contact asymptotics
	of Sec.~\ref{sec:contact-profiles}. The Legendre transform gives
	\begin{equation}
	 L_\rho=-\mu,\quad L_j=p,\qquad
	 D^2 L=\begin{pmatrix}-c+a^2/b&-a/b\\-a/b&1/b\end{pmatrix},\quad
	 \det D^2L=-c/b=s^2>0 .
	 \label{eq:action-convex}
	\end{equation}
	Thus $L$ is strictly convex in $(\rho,j)$ and $\HH$ strictly concave
	in $\rho$ at fixed $p$. Continuity of the first derivatives extends
	these statements to segments passing through the central state.

	\paragraph{Continuing the conservation law.}
	Let $\pm x_b(\tau)$ be the edges and $p_b(\tau)$ their common bias.
	The right edge has slope $\dot x_b/J=\sinh p_b$.
	Differentiating $Y=-S'(\sinh p_b)$ in the lower half and reflecting
	in time gives
	\[
	 \dot p_b=-\frac{J}{R\cosh p_b\,S''(|\sinh p_b|)}<0 .
	\]
	By Appendix~\ref{app:invertibility} the derivative is finite throughout
	the open time interval. Set $\mu_b=J(\cosh p_b+\Delta)>0$.
	Keep $(\widetilde p,\widetilde\mu)=(p,\mu)$ in the liquid.
	In each frozen region take $\widetilde p=p_b(\tau)$ and integrate
	$\partial_x\widetilde\mu=-\dot p_b$ from the adjacent edge,
	\begin{equation}
	 \widetilde\mu=\begin{cases}
	  \mu_b-\dot p_b(x-x_b),&x\ge x_b,\\
	  -\mu_b-\dot p_b(x+x_b),&x\le-x_b .
	 \end{cases}
	 \label{eq:frozen-calibration}
	\end{equation}
	The traces agree across the edges, and boundedness makes the center
	removable. Hence $(\widetilde\mu,\widetilde p)$ is divergence-free
	in $(x,\tau)$ throughout the open slab.

	The sign of $\dot p_b$ is essential. At the empty edge a trial density
	can only increase, so the supporting slope $-\mu_b$ of $L$ may be
	lowered. At the full edge the slope $+\mu_b$ may be raised.
	Equation~\eqref{eq:frozen-calibration} gives precisely these inequalities,
	$\widetilde\mu\ge\mu_b$ on the right and $\widetilde\mu\le-\mu_b$
	on the left. Indeed $L(\rho,j)\ge\widetilde p j-\HH(\rho,\widetilde p)$,
	and concavity bounds $\HH$ from above by its tangent at the frozen
	filling. Thus for $v=u-u_*$ the same inequality holds everywhere,
	\begin{equation}
	 L(-u_x,u_\tau)-L(-u_{*x},u_{*\tau})\ge
	 \widetilde\mu v_x+\widetilde p v_\tau .
	 \label{eq:support-height}
	\end{equation}

	\paragraph{Minimality.}
	By the conservation law, the right-hand side of \eqref{eq:support-height}
	is the divergence $\partial_x(\widetilde\mu v)+\partial_\tau(\widetilde p v)$.
	To integrate up to the walls we must control the large bias there.
	Near the contacts
	Appendix~\ref{app:invertibility} gives $|p|=\log(h/r)+o(1)$,
	$|j|\le C/r$ and $\delta=1-|Y|\le Cr^2$. Thus
	$|\widetilde p|\le C(1+|\log\delta|)$ and
	$|j_*|\le C\delta^{-1/2}$, where $j_*=u_{*\tau}$.
	Since $-\HH(\rho,0)\le L(\rho,j_*)\le p j_*-\HH(\rho,0)$
	and the liquid has bounded width, $u_*$ has finite action and belongs
	to the stated class.

	For a general competitor we use the uniform bound
	$|j(\rho,p)|\le C e^{|p|}$ from the same estimates and boundedness
	away from the contacts. Integration in $p$ and the Legendre transform
	give
	\[
	 L(\rho,j)\ge c_0|j|\log(1+|j|/J)-C_0,\qquad c_0>0 .
	\]
	Consequently $|v_\tau|\log(1+|v_\tau|/J)$ is integrable on bounded
	spatial intervals up to the walls.

	Choose $A_x$ so that $|x|<A_x$ contains the liquid. Integrate
	\eqref{eq:support-height} over this strip, omitting a time interval
	of length $\varepsilon$ at each wall.
	On this rectangle the extended field is continuous and divergence-free,
	so integration by parts follows by smooth approximation.
	The spatial fluxes are nonnegative. Indeed $v\ge0$ on both frozen
	sides by the density bound and spatial normalization, and
	$\widetilde\mu$ has opposite signs on the two sides.
	On each temporal cut the zero trace of $v$ at the adjacent wall gives
	\[
	 \int_{-A_x}^{A_x}|v|\,\dd x
	 \le\int_{\text{adjacent strip}}|v_\tau|\,\dd x\,\dd\tau
	 =o(1/|\log\varepsilon|).
	\]
	For the last estimate split at $|v_\tau|=\varepsilon^{-1/2}$ in
	fixed units. The smaller values give $O(\sqrt\varepsilon)$ and the
	larger ones obey the logarithmic integrability bound. The time flux
	therefore vanishes as $\varepsilon\downarrow0$.

	Letting $A_x\to\infty$ now gives $I[u]\ge I[u_*]$. In fact the
	difference bounds the integral of the nonnegative defect in
	\eqref{eq:support-height}. Equality forces the slopes to agree
	by strict convexity in the liquid and strict concavity of $\HH$
	in the frozen supporting inequalities. The wall heights fix the
	additive constant, proving uniqueness.

	\paragraph{Duration variation.}
	In the liquid $\partial_\tau\HH=-\partial_x(\mu j)$. Both $\HH$
	and $\mu j$ vanish at the finite-bias edges, and the central state
	is removable by boundedness. Thus $\mathcal E=\int\HH\,\dd x$
	is conserved and can be evaluated on the middle slice.

	To vary $T$ without changing the solution near either contact,
	transport the height by $\widetilde\tau=\tau+\epsilon f(\tau)$,
	with $f=-1/2$ near the lower wall and $f=1/2$ near the upper one.
	The transported action has derivative
	\[
	 \left.\frac{\dd}{\dd\epsilon}\right|_0
	 \int(1+\epsilon f')L\left(\rho,\frac{j}{1+\epsilon f'}\right)\dd x\,\dd\tau
	 =-\int f'\HH\,\dd x\,\dd\tau=-\mathcal E .
	\]
	Here $f'$ is supported away from the contacts. The bias stays bounded
	there. The finite-bias edge limit $j/\min(\rho,1-\rho)\to J\sinh p$
	and monotonicity in $p$ also bound the bias after rescaling the
	current, justifying differentiation. The transported action bounds
	$I_*(T+\epsilon)$ from above, with equality at $\epsilon=0$.
	Since $I_*\propto T^2$ by dilation, the two derivatives agree.
	We obtain $-\partial_T I_*=\mathcal E$ and $-I_*=T\mathcal E/2$.

	\clearpage
	\section{Direct dressed representation and six-vertex correspondence}\label{app:vertices}
	
\begin{figure}[htbp]
		\centering\includegraphics[width=.96\linewidth]{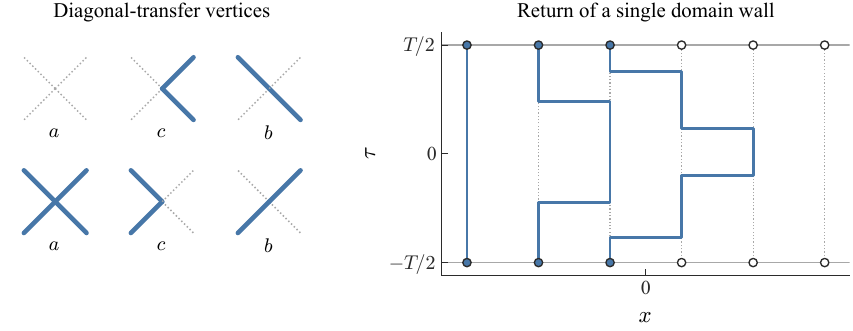}
		\caption{Diagonal transfer on a pair of sites and a return history on six sites. In the basis of
	\eqref{eq:localR} the two legs of each pair are read from left to right. Solid blue legs
	are occupied and dotted legs empty. Filled and open circles denote the prescribed
	occupations; horizontal steps are exchanges.}
		\label{fig:vertices}
	\end{figure}

	Figure~\ref{fig:vertices} shows the elementary hops in the diagonal transfer direction.

	Conservation of occupation at each vertex is the ice rule: orient the bonds
	upwards and reverse each occupied arrow. For arrow-reversal-invariant weights,
	the transfer matrix in the basis $00,01,10,11$ is
	\begin{equation}
		\check R=
		\begin{pmatrix}
			a&0&0&0\\0&c&b&0\\0&b&c&0\\0&0&0&a
		\end{pmatrix},
		\qquad d=\frac{a^2+b^2-c^2}{2ab}.
		\label{eq:localR}
	\end{equation}
	On an unlike pair, $b$ is the weight for a hop and $c$ the weight for staying in place.
	
	For $a=1$, extend the diagonals of an $N$-by-$N$ square by frozen pairs so that
	successive layers act alternately on even and odd bonds. The added vertices are forced
	and have weight one. Cutting them away leaves the six-vertex domain-wall boundary
	conditions (arrows in on two opposite sides, out on the other two)~\cite{S17,KZJ,S22}.
	
	To match the staggered generator $J\Hmic_0(-\Delta)$, keep the six-vertex
	anisotropy $d=-\Delta$ fixed and set $b=R/N$.
	Then $c=\sqrt{1-2db+b^2}=1-db+O(b^2)$. On an unlike pair the exchange
	entry $b$ and the diagonal correction $-db$ are just the entries of
	$2b\Hmic_{0,\mathrm{bond}}(d)$. Two successive layers act once on every bond,
	giving $1+2b\Hmic_0(d)+O(b^2)$ on a fixed finite chain.
	The $2N-1$ diagonal layers give $N-1$ pairs and one end layer,
	which tends to the identity. The total time tends to $2Nb=JT$. With these conventions the
	Hamiltonian-limit identity of Ref.~\cite[Eq.~(9)]{S17} reads
	\begin{equation}
		\mathcal A(T)=\lim_{N\to\infty} Z_N\!\left(1,\frac{JT}{2N},
		\sqrt{1-\frac{dJT}{N}+\frac{(JT)^2}{4N^2}}\right).
		\label{eq:trotter}
	\end{equation}
	The fixed-chain expansion explains the normalization of the cited identity.
	The arguments of $Z_N$ are the weights $a,b,c$; an insertion of $\hat n_x$
	reads the occupation on the corresponding cut. Ref.~\cite{S22} uses $2\Hmic_0(d)$ at time $R$ in
	Eq.~(1) and $\Hmic_0(d)$ on a slab of half-height $R$ in Eqs.~(49)--(50). Spin reversal
	relates our particles to those of Refs.~\cite{S17,S22}.
	
	\paragraph{Dressed representation of the potential.}
	We first derive the formula for $\phi$ in \eqref{eq:direct-fields} from
	the strip equation.
	For $0<\gamma<\pi$, $B>0$ and $0<\chi<\chi_*$, let
	$F=\mathcal I_{B,\chi}[g]$ with $g$ analytic in a neighborhood of
	the shifted interval. In the notation of Sec.~\ref{sec:parametric},
	varying the endpoints in \eqref{eq:dressing} as in
	Ref.~\cite[App.~A.2]{JA} gives
	\[
	 F_B=Z(g_+^{\rm dr}+g_-^{\rm dr}),\qquad
	 F_\chi=\ii Z(g_+^{\rm dr}-g_-^{\rm dr}),\qquad
	 (\partial_B\pm\ii\partial_\chi)g_\pm^{\rm dr}=(Z'/Z)g_\mp^{\rm dr}.
	\]
	The first two identities give $G[F]=2Zg_-^{\rm dr}$, as used in
	\eqref{eq:direct-vw}. Together with $sZ^2=\pi$, the three identities
	imply $\mathcal L F=0$.
	At $B=0$, $F=0$ and $F_B=2g(\ii\chi)$. By
	\eqref{eq:edgep} and \eqref{eq:edgeS},
	\[
	 \frac{h f_\gamma(\ii\chi)}{a_1(\ii\chi)}
	 =q^2\frac{\sin v\sin(\gamma-v)}{\sin^2(qv)}-\cosh p
	 =S(\sinh p),\qquad v=\chi_*-\chi .
	\]
	By \eqref{eq:support} the two solutions $h\mathcal I_{B,\chi}[f_\gamma]$
	and $\phi$ thus agree in value and normal derivative on the empty edge.
	Their difference extends by zero across this edge as a solution of
	the same equation. Analyticity of $s$ (Appendix~\ref{app:invertibility})
	then gives equality throughout the sector.

	\paragraph{Comparison of the height profiles.}
	The fixed-weight bulk free energy~\cite{KZJ,BF} formally reproduces
	\eqref{eq:rate}. To compare the tangent planes throughout the liquid
	we use the formula announced by
	Bufetov~\cite[Eq.~(2.13) and Theorem~3.2]{Bufetov} for
	$-1<d\le1/2$, or $-1/2\le\Delta<1$. In coordinates $(x_s,y_s)$ on
	the unit square set
	\[
	 x_s+y_s=1-bX,\qquad y_s-x_s=Y .
	\]
	Dividing the frozen heights $0$ and $x_s+y_s-1$ by $b$ gives $0$ and
	$-X$, as required for $u/R$. The angles $\gamma,\delta$ of
	Ref.~\cite{Bufetov} are $\pi-\gamma,\gamma$ here. We denote its
	parameter $u$ by $\epsilon=\arg(1/b+\cos\gamma+\ii h)=bh+O(b^2)$
	and its first pair of state coordinates by $(2B,2\chi)$.

	The kernel and driving term of Ref.~\cite{Bufetov} satisfy
	$2k(2z)=-\K(z)$ and $2A(2z)=a_1(z)$. The rank-one determinant
	identity then gives $\mathrm D_{2B}[g]=\mathcal I_{B,0}[2g(2\,\cdot)]$.
	The first family of affine functions in that work becomes
	\begin{equation}
	 \Phi_s=x_s\rho(B,\chi-\epsilon/2)+y_s\rho(B,\chi+\epsilon/2)
	            -\mathcal I_{B,\chi}[2\ell_\epsilon(2\,\cdot)] .
	 \label{eq:buf-plane}
	\end{equation}
	Expanding the last term before dressing, we find
	\begin{align*}
	 2\ell_\epsilon(2z)
	 &=\frac{\sin(\gamma-\epsilon)}
	         {\pi[\cosh(2z)-\cos(\gamma-\epsilon)]}
	   -\frac{q\sin(q\epsilon)}
	          {\pi[\cosh(2qz)+\cos(q\epsilon)]}\\
	 &=a_1(z)-\epsilon f_\gamma(z)+O(\epsilon^2).
	\end{align*}
	By \eqref{eq:direct-fields}, the dressed integral of this expression
	is $\rho-b\phi+O(b^2)$. The order-one terms in \eqref{eq:buf-plane}
	cancel. Using \eqref{eq:sea-current} for the two shifted densities gives
	\begin{equation}
	 \frac{\Phi_s}{b}=\phi-\rho X+Y\frac{j}{J}+O(b).
	 \label{eq:buf-limit}
	\end{equation}
	This is the plane in \eqref{eq:height-reconstructed} before taking the envelope.
	On compact subsets of $B>0$, $0<\chi<\chi_*$ the expansion holds
	also for the first state derivatives, so stationarity gives
	\eqref{eq:inverse} in the lower right quarter of the liquid.
	Reflections give the other three quarters. At the center the separate
	height formula $\epsilon/(2\gamma)$ divided by $b$ tends to
	$h/(2\gamma)$, in agreement with \eqref{eq:transfer}.

	The order of limits matters here. For the six-vertex limit shape
	we first take $N\to\infty$ at fixed $b>0$, so that $R=Nb\to\infty$.
	Only then do we let $b\to0$. For the quantum chain we first take
	$N\to\infty$ at fixed $R$ in \eqref{eq:trotter}, so that $b=R/N\to0$.
	Only then do we let $R\to\infty$. Deducing the quantum limit shape
	from the fixed-weight result would require uniform control of the
	height error after division by $b$.

\end{document}